\PassOptionsToPackage{prologue,dvipsnames,svgnames,x11names,table,dvipsnames*}{xcolor}

\documentclass[review=false]{jfp-epi}

\usepackage{pdftexcmds}
\usepackage{ifthen}
\usepackage{subfiles}

\usepackage[T1]{fontenc}
\usepackage{mathtools}
\usepackage{listings}
\usepackage{subcaption}
\usepackage{enumitem}
\usepackage{xspace}

\usepackage{lstparams}
\usepackage{lsths}

\lstdefinestyle{minipage}{aboveskip=-.25\baselineskip,belowskip=-.5\baselineskip}  

\newcommand*{\inlinecodestyle}{\footnotesize\ttfamily}
\newcommand\cd[1]{\lstinline[basicstyle=\inlinecodestyle,breakatwhitespace]{#1}}

\newcommand\cdh[1]{\lstinline[basicstyle=\inlinecodestyle,style=Haskell,breakatwhitespace]{#1}}
\newcommand\cdhm[1]{\lstinline[basicstyle=\inlinecodestyle,style=Haskell,breakatwhitespace,mathescape]|#1|}
\newcommand{\cdhx}[1]{\cdh{#1}\xspace}
\newcommand{\cdhmx}[1]{\cdhm{#1}\xspace}
\newcommand{\cdhmtx}[1]{\cdhm{${#1}$}\xspace}

\usepackage[capitalize, nameinlink]{cleveref}

\newtheorem{theorem}{Theorem}[section]

\usepackage{xspace}

\makeatletter
\newcommand\etc{\@ifnextchar.{\textit{etc}\xspace}{\textit{etc.\@}\xspace}}
\newcommand\etal{\@ifnextchar.{\textit{et al}\xspace}{\textit{et al.\@}\xspace}}
\makeatother
\newcommand\ie{\textit{i.e.,\xspace}}
\newcommand\eg{\textit{e.g.,\xspace}}

\newcommand{\Coq}{Rocq\xspace}
\newcommand{\RocqAKACoq}{Rocq Prover (formerly Coq)\xspace}

\newcommand{\QuickCheck}{QuickCheck\xspace}

\newcommand{\LiquidHaskell}{\textsc{Liquid Haskell}\xspace}
\newcommand\irisc{Iris$^{\$}$\xspace}

\newcommand{\MemoristMonad}{Memorist monad\xspace}
\newcommand{\MemoristRepresentation}{Memorist representation\xspace}
\newcommand{\ancestralThunkNaming}{ancestral thunk naming\xspace}
\newcommand{\ancestralThunkNamingAbbr}{ANT\xspace}

\newcommand{\mathtext}[1]{\ensuremath{\text{#1}}}

\newcommand{\optArg}[2]{\expandafter\ifx\expandafter\relax\detokenize{#1}\relax\else{#2}\fi}

\newcommand{\cdNonEmptyCstr}[2]{\mathtext{{#1}:|[{#2}]}}

\newcommand{\cdThunk}{\mathtext{Th}}
\newcommand{\cdThName}{\mathtext{ThName}}
\newcommand{\cdThNameFromInt}{\mathtext{fromInt}}
\newcommand{\cdThunkVal}{\mathtext{tval}}
\newcommand{\cdThNameCstr}[2]{\mathtext{\cdThName\ (\cdNonEmptyCstr{#1}{#2})}}
\newcommand{\cdNNext}{\mathtext{nnext}}
\newcommand{\cdNShift}{\mathtext{nshift}}
\newcommand{\cdAnnot}{\mathtext{Annot}}
\newcommand{\cdAnCost}{\mathtext{acost}}
\newcommand{\cdAnUsage}{\mathtext{ausage}}
\newcommand{\cdCost}{\mathtext{Cost}}
\newcommand{\cdCplus}{\mathtext{cplus}}
\newcommand{\cdOnetick}{\mathtext{onetick}}
\newcommand{\cdNameCost}{\mathtext{NameCost}}
\newcommand{\cdUSet}{\mathtext{USet}}
\newcommand{\cdAnnotZero}{\mathtext{azero}}
\newcommand{\cdAnnotAdd}{\mathtext{add}}
\newcommand{\cdCostAnnot}{\mathtext{costAnnot}}
\newcommand{\cdUsageAnnot}{\mathtext{usageAnnot}}
\newcommand{\cdFromCost}{\mathtext{fromCost}}

\newcommand{\cdUseThunk}{\mathtext{useThunk}}

\newcommand{\cdAnnotated}{\mathtext{Annotated}}
\newcommand{\cdAnnotatedValue}{\mathtext{value}}
\newcommand{\cdAnnotatedAnnot}{\mathtext{annot}}
\newcommand{\cdAnnotT}{\mathtext{AnnotT}}
\newcommand{\cdRunAnnotT}{\mathtext{runAnnotT}}
\newcommand{\cdMonadAnnot}{\mathtext{MonadAnnot}}
\newcommand{\cdMonadCount}{\mathtext{MonadCount}}
\newcommand{\cdMSt}{\mathtext{MSt}}
\newcommand{\cdMonadMemorist}{\mathtext{MonadMemorist}}
\newcommand{\cdClassMemorist}{\mathtext{Memorist}}
\newcommand{\cdRunMemorist}{\mathtext{runM}}
\newcommand{\cdMemoristBaseT}{\mathtext{MemoristBaseT}}
\newcommand{\cdRunMemoristBaseT}{\mathtext{runMBT}}
\newcommand{\cdMemoristBasicT}{\mathtext{MemoristT}}
\newcommand{\cdMemoristBasicM}{\mathtext{MemoristM}}

\newcommand{\cdMemoristAltT}{\mathtext{MemoristT}}
\newcommand{\cdMemoristAltM}{\mathtext{MemoristM}}

\newcommand{\cdAnnotate}{\mathtext{annotate}}
\newcommand{\cdWrapA}{\mathtext{wrapA}}
\newcommand{\cdInitstate}{\mathtext{initstate}}
\newcommand{\cdToThName}{\mathtext{toThName}}
\newcommand{\cdTick}{\mathtext{tick}}
\newcommand{\cdLazy}{\mathtext{lazy}}
\newcommand{\cdForce}{\mathtext{force}}
\newcommand{\cdGenNameBasic}{\mathtext{genName}}
\newcommand{\cdGenNameAlt}{\mathtext{genName}}
\newcommand{\cdEnclose}{\mathtext{enclose}}

\newcommand{\cdClassRepr}{\mathtext{Repr}}
\newcommand{\cdTypeRep}{\mathtext{Rep}}
\newcommand{\cdReprM}{\mathtext{reprM}}
\newcommand{\cdAbstract}{\mathtext{abstract}}
\newcommand{\cdFromPureOne}{\mathtext{fromPure1}}
\newcommand{\cdFromPureTwo}{\mathtext{fromPure2}}

\newcommand{\cdListT}{\mathtext{ListT}}
\newcommand{\cdNilT}{\mathtext{NilT}}
\newcommand{\cdConsT}{\mathtext{ConsT}}

\newcommand{\cdSMaybe}{\mathtext{SMaybe}}
\newcommand{\cdSPair}{\mathtext{SPair}}
\newcommand{\cdSList}{\mathtext{SList}}

\newcommand{\cdClassDemand}{\mathtext{Demand}}
\newcommand{\cdTypeDem}{\mathtext{Dem}}
\newcommand{\cdFullDemand}{\mathtext{fullDemand}}
\newcommand{\cdUsage}{\mathtext{usage}}
\newcommand{\cdMinDemand}{\mathtext{minDemand}}
\newcommand{\cdDemandArb}{\mathtext{DemandArb}}
\newcommand{\cdArbDemFrom}{\mathtext{arbDemandFrom}}
\newcommand{\cdArbWrap}{\mathtext{arbitraryWrap}}
\newcommand{\cdReprDemand}{\mathtext{ReprDemand}}
\newcommand{\cdReprDemandArb}{\mathtext{ReprDemandArb}}

\newcommand{\cdThunkDem}{\mathtext{ThD}}
\newcommand{\cdNeed}{\mathtext{Need}}
\newcommand{\cdSkip}{\mathtext{Skip}}
\newcommand{\cdListD}{\mathtext{ListD}}
\newcommand{\cdNilD}{\mathtext{NilD}}
\newcommand{\cdConsD}{\mathtext{ConsD}}
\newcommand{\cdSizeD}{\mathtext{sizeD}}

\newcommand{\cdSumcost}{\mathtext{sumcost}}
\newcommand{\cdCalcCost}{\mathtext{calcCost}}
\newcommand{\cdForAllDem}{\mathtext{forAllDemand}}
\newcommand{\cdCompSpecAllDemBy}{\mathtext{compSpecAllDemandBy}}
\newcommand{\cdUpperboundby}{\mathtext{upperboundby}}
\newcommand{\cdLowerboundby}{\mathtext{lowerboundby}}
\newcommand{\cdExactly}{\mathtext{exactly}}

\newcommand{\cdUpperboundWith}{\mathtext{upperboundWith}}

\newcommand{\cdTakeM}{\mathtext{takeM}}
\newcommand{\cdQCTakeBound}{\mathtext{qc\_takeBound}}
\newcommand{\cdRepeatM}{\mathtext{repeatM}}
\newcommand{\cdReplicateM}{\mathtext{replicateM}}
\newcommand{\cdAppendM}{\mathtext{appendM}}
\newcommand{\cdReverseM}{\mathtext{reverseM}}
\newcommand{\cdFoldrM}{\mathtext{foldrM}}
\newcommand{\cdFoldlM}{\mathtext{foldlM}}
\newcommand{\cdMapMM}{\mathtext{mapMM}}
\newcommand{\cdConcatM}{\mathtext{concatM}}
\newcommand{\cdConcatLM}{\mathtext{concatLM}}
\newcommand{\cdConcatMapM}{\mathtext{concatMapM}}
\newcommand{\cdConcatMapUnf}{\mathtext{concatMap'}}  
\newcommand{\cdConcatMapUnfM}{\mathtext{concatMapM'}}
\newcommand{\cdSingletonM}{\mathtext{singletonM}}
\newcommand{\cdConcatMapSingleM}{\mathtext{cmsM1}}
\newcommand{\cdConcatMapSingleUnfM}{\mathtext{cmsM2}}

\newcommand{\cdInsertionSortM}{\mathtext{insertionSortM}}
\newcommand{\cdInsertM}{\mathtext{insertM}}
\newcommand{\cdMergesortM}{\mathtext{mergesortM}}
\newcommand{\cdMergeAllM}{\mathtext{mergeallM}}
\newcommand{\cdSplitM}{\mathtext{splitM}}

\newcommand{\cdQueue}{\mathtext{Queue}}
\newcommand{\cdQEmpty}{\mathtext{empty}}
\newcommand{\cdEnqueue}{\mathtext{enqueue}}
\newcommand{\cdDequeue}{\mathtext{dequeue}}
\newcommand{\cdQueueT}{\cdQueue\mathtext{T}}
\newcommand{\cdQEmptyM}{\cdQEmpty\mathtext{M}}
\newcommand{\cdEnqueueM}{\cdEnqueue\mathtext{M}}
\newcommand{\cdDequeueM}{\cdDequeue\mathtext{M}}
\newcommand{\cdBatchedQueue}{\mathtext{Batched}}
\newcommand{\cdBatchedQueueT}{\cdBatchedQueue\mathtext{T}}
\newcommand{\cdBankersQueue}{\mathtext{Bankers}}
\newcommand{\cdBankersQueueT}{\cdBankersQueue\mathtext{T}}
\newcommand{\cdQCheck}{\mathtext{check}}
\newcommand{\cdQCheckM}{\mathtext{checkM}}
\newcommand{\cdQOp}{\mathtext{Op}}
\newcommand{\cdOpEnq}{\mathtext{Enq}}
\newcommand{\cdOpDeq}{\mathtext{Deq}}
\newcommand{\cdTrace}{\mathtext{Trace}}
\newcommand{\cdSeqTrace}{\mathtext{SeqTrace}}
\newcommand{\cdLSTrace}{\mathtext{LSTrace}}
\newcommand{\cdTraceSize}{\mathtext{traceSize}}
\newcommand{\cdRunTrace}{\mathtext{runTrace}}
\newcommand{\cdRunOpFromPure}{\mathtext{runOpFromPure}}
\newcommand{\cdRunTraceFromPure}{\mathtext{runTraceFromPure}}
\newcommand{\cdPropBatchedTraceCost}{\mathtext{prop\_batchedRunTraceCost}}
\newcommand{\cdPropBankersTraceCost}{\mathtext{prop\_bankersRunTraceCost}}
\newcommand{\cdPotential}{\mathtext{potential}}

\newcommand{\cdPropBankersAmortizedCost}{\mathtext{prop\_bankersAmortized}}

\newcommand{\cdComposeM}{\mathtext{composeM}}
\newcommand{\cdCurryKM}{\mathtext{curryKM}}
\newcommand{\cdUncurryKM}{\mathtext{uncurryKM}}

\begin{document}

\title{QuickChecking the Cost of Laziness over Infinite Structures}

\author{Xing Li}
\orcid{0009-0008-8930-6159}
\affiliation{%
  \institution{University of Melbourne}
  \city{Victoria}
  \country{Australia}
  \authoremail{x.li170@student.unimelb.edu.au}
}
\author{Yao Li}
\orcid{0000-0001-8720-883X}
\affiliation{%
  \institution{Portland State University}
  \city{Portland, Oregon}
  \country{United States}
  \authoremail{liyao@pdx.edu}
}
\author{Peter Schachte}
\orcid{0000-0001-5959-3769}
\affiliation{%
  \institution{University of Melbourne}
  \city{Victoria}
  \country{Australia}
  \authoremail{schachte@unimelb.edu.au}
}
\author{Christine Rizkallah}
\orcid{0000-0003-4785-2836}
\affiliation{%
  \institution{University of Melbourne}
  \city{Victoria}
  \country{Australia}
  \authoremail{christine.rizkallah.csr@gmail.com}
}

\begin{abstract}
We present the first general framework for property-based testing of the
computational cost of lazy functional programs. Cost specifications are
written as executable properties and tested, \QuickCheck-style, against randomly
generated inputs \emph{and demands}, yielding concrete counterexamples when
they fail. The framework rests on a cost semantics with a new naming
technique that makes cost testing practical even for infinite data structures.
Under call-by-need, cost depends not only on a program and its input, but
also on the demand placed on the result and on sharing between computations.
The executable Memorist Semantics provides an oracle for determining these costs,
but its global counter for naming thunks causes each name to depend on all previous
thunk creations.
As a result, assigning a name can force the evaluation of unneeded computations,
causing divergence even for simple corecursive programs such as \texttt{replicate}.
We eliminate this dependency using \emph{\ancestralThunkNaming} (\ancestralThunkNamingAbbr):
each thunk is named by the path from the root thunk to its creation point in
the computation tree, with each step recording its local position among the
thunks created by the expression that produced it.
We formalize the Memorist Semantics with \ancestralThunkNamingAbbr in the \RocqAKACoq
and prove that it computes the same call-by-need costs as the original semantics,
establishing the soundness of our naming technique. Building on this
semantics, we implement a practical cost testing framework in Haskell by
extending \QuickCheck with demand generators and cost combinators. Our case
studies include functions over infinite data structures, testing folklore
results on the cost of using \texttt{foldr} versus \texttt{foldl} under lazy
evaluation, and confirming the cost advantage of Okasaki's banker's queues
over batched queues. Concrete counterexamples are produced whenever
claimed cost bounds are violated.
\end{abstract}


\maketitle

\section{Introduction}\label{sec:intro}

Property-based testing tools such as
\QuickCheck~\citep{ClaessenH2000QuickCheck} have become a standard means of
validating program behaviour. A programmer expresses a specification as an
executable property and uses the tool to test it on randomly generated inputs,
obtaining a concrete counterexample when the property fails.
First developed for Haskell, property-based testing is now a common, practical
testing technique across many modern programming languages.
We investigate whether the same approach can be applied to test not only what a
program computes but also what it costs, and whether it can do so even for
lazy programs over infinite structures.

Computational cost is central to how programs are evaluated. Programmers
routinely make cost claims, from establishing complexity bounds to comparing implementations.
Yet there is currently no general, principled method to state a cost bound as a property
and have it checked by a testing tool that searches for inputs violating the bound
for lazy functional languages such as Haskell.

One challenge arises from the fact that, under call-by-need (lazy) evaluation,
the cost of a computation depends not only on the program and its input,
but also on which parts of the result are demanded and on how intermediate computations are shared.
These features are what make lazy functional programming highly expressive.
As \citet{Hughes1989Why} argues, laziness provides essential glue for modular
programming: a producer may generate a potentially infinite structure, such as an
infinite stream of approximations or a complete game tree, while a
separately written consumer determines how much of that structure is computed.

Consequently, demand-driven evaluation and sharing that complicate cost analysis
are inseparable from what makes laziness worth using. This is most pronounced for
infinite structures which are a key feature of lazy programming.
A property-based cost-testing tool that cannot handle this setting would
miss many of the interesting and useful cases.

Cost under this discipline is inherently a property of a producer and consumer in combination,
and neither can be assigned a cost in isolation.
A framework for testing the cost of lazy programs should therefore be able to:
(1)~\emph{count} the cost of a computation as it lazily evaluates,
(2)~\emph{track demand}, so that the cost reflects only the part of the result that is actually needed,
(3)~\emph{respect sharing}, so that the cost of computation is never counted more than once,
and importantly,
(4)~\emph{handle infinite structures}, so that testing proceeds properly whenever the demanded portion is finite.

Despite substantial work on cost semantics for call-by-need,
no general analogue of \QuickCheck exists for testing computational cost.
The only existing property-based testing approach to lazy cost analysis~\citep{Lorenzen2025Lightweight}
targets amortized bounds for persistent data structures rather than
cost specifications for arbitrary functions.

Executable cost semantics for lazy languages can serve as a foundation for property-based cost testing,
providing the oracle that determines the cost against which a cost specification is checked.
However, existing cost semantics for lazy languages, both pen-and-paper and formalized ones,
require fundamental changes before they can play this role.

The standard semantics~\citep{Launchbury1993Natural} is based on mutable heaps,
making it difficult to mechanically analyse.
The Clairvoyance Semantics~\citep{HackettH2019Call,LiXW2021Reasoning} is defined
using nondeterminism and is not directly executable.
Although an executable implementation may be possible, it is doubtful
how tractable it would be, given nondeterminism entails exponential search.
The Demand Semantics~\citep{BjernerH1989Composition,XiaIKCC2024Story} introduces
an additional backward semantics for demand tracking and requires the entire program to be
re-evaluated whenever the demand changes, raising efficiency concerns when applied to testing.

The Memorist Semantics~\citep{LiLSR2026Memorist} is a deterministic and executable cost semantics
for lazy programs not based on mutable heaps.
It records the cost and usage of every thunk in a single evaluation pass, allowing
the cost for any demand to be recovered afterwards without re-evaluation.
It was therefore conjectured to be suitable for testing when it was initially proposed.
However, the semantics strictly evaluates every individual piece
of the program to obtain fine-grained cost-related information
while identifying thunks by assigning them unique names.
Adapting it to nonstrict evaluation is insufficient:
naming thunks requires tracking a \emph{global} state of assigned names,
which ultimately forces evaluation everywhere and prevents it from supporting potentially infinite data structures.

In this paper, we remove this dependency by introducing a new naming technique,
\emph{\ancestralThunkNaming} (\ancestralThunkNamingAbbr). Under this technique,
each thunk derives its name from the branch of the computation tree that led to its creation.
Using the \ancestralThunkNamingAbbr naming, we develop a variant of the Memorist Semantics that
retains the ability to recover the cost of every demand from a single annotated execution (lazily evaluated)
while additionally supporting computations over potentially infinite data structures.
For the present work, we focus on time cost, typically modelled by the number of function invocations.

The resulting semantics underpins the first general-purpose framework for
property-based testing the computational cost of lazy functional programs.
Importantly, our approach allows the entire cost analysis to be implemented
purely functionally, without the need for features that are unsafe or
specific to the language it is implemented in.

With our framework, programmers can write arbitrary cost specifications for ordinary lazy
functions, including functions over potentially infinite data structures,
test them efficiently against randomly generated inputs and demands,
and obtain a concrete counterexample when a specification fails.
In addition to testing based on randomly generated instances of input to functions,
in practice, one may be interested in testing randomly generated scenarios
that describe, \eg~different sequences of operations on a data structure.
This can also be handled using our framework, if there is a suitable
representation to model such scenarios.

The contributions of our work are as follows.
\vspace{-1ex}
\begin{enumerate}
  \item \textbf{\ancestralThunkNamingAbbr naming and a lazy Memorist Semantics.}
        We identify the global name counter as a source of unnecessary evaluation
        in the original Memorist Semantics and replace it with \ancestralThunkNamingAbbr
        naming, a naming technique in which a thunk's name identifies
        its position in the execution path that leads to the evaluation of the expression.
        The resulting semantics supports ordinary lazy programs, including
        computations over potentially infinite data structures such as
        \cdh{repeat} and \cdh{replicate}~(\cref{sec:overview}).
        
  \item \textbf{Formalization of the variant semantics and a correctness proof.}
        We formalize our variant of the Memorist Semantics in the \RocqAKACoq and
        verify that it is sound with respect to the original semantics and
        computes the correct lazy cost, thereby increasing confidence in our
        framework~(\cref{sec:formalisation}).

  \item \textbf{Demand-parametric cost specifications.}
        We model external demand explicitly, creating demand generators, and
        show how the lazy evaluation cost for any demand on a program's result
        can still be recovered from a single annotated
        execution~(\cref{sec:interface--demand-type}).

  \item \textbf{Property-based testing for lazy computational cost.}
        We extend \QuickCheck with generators and shrinkers for demands together
        with combinators such as \cdh{upperboundby}, \cdh{lowerboundby},
        \cdh{exactly}, and \cdh{forAllDemand}, allowing arbitrary cost
        specifications to be expressed as executable properties. Failed tests
        report both the input and the demand responsible for the
        violation~(\cref{sec:interface--random-demand,sec:interface--testing-spec}).

  \item \textbf{Case studies and testing folklore cost hypotheses.}
        We evaluate the framework on a collection of examples, including
        computations over potentially infinite data structures and well-known
        performance folklore results comparing \cdh{foldr} and \cdh{foldl}, and
        comparing Okasaki's banker's queue to the batched queue.
        The framework confirms the expected bounds where they hold and produces
        concrete counterexamples for bounds that do not hold.
        The queue case study also demonstrates the use of our framework in
        testing randomly generated scenarios~(\cref{sec:casestudies}).
\end{enumerate}

We implement our framework%
\footnote{Source code publicly available at https://github.com/hzelkatz/memorist-hs-pbt/tree/jfp-submission}
in Haskell because it is both the dominant lazy functional language and the birthplace of \QuickCheck.
However, the underlying semantics and testing methodology are not specific to Haskell
and should transfer readily to other lazy functional languages.

\section{Background}\label{sec:background}

Property-based testing (PBT) is a testing technique that runs programs on randomly generated input in order to falsify given properties.
Although successfully passing tests does not guarantee the correctness of the properties (unlike formal verification),
it provides a practical means of increasing our confidence in program correctness.
More importantly, it offers a semi-automatic and efficient way of discovering counterexamples to specifications that do not hold.
Counterexamples provide programmers with useful information to help them detect and fix flaws in their code.

The \QuickCheck framework~\citep{ClaessenH2000QuickCheck} facilitates this approach to testing in Haskell,
where properties are defined as Haskell functions.
Such functions usually return values of type \cdh{Bool} or \cdh{Property},
with the latter introduced by the library to allow expressing complex properties compositionally, such as those involving implications.
One defines generators of type \cdh{Gen a} to control how values of a type \cdh{a} are randomly generated.

If a property is falsified by some input during testing, that input serves as a counterexample.
Sometimes the randomly generated input is larger or more complex than necessary.
In such cases, \textit{shrinkers} for a type can be defined to shrink the counterexample
whenever possible.

In \QuickCheck, the \cdh{Arbitrary} typeclass
\begin{lstlisting}[style=Haskell]
  class Arbitrary a where
    arbitrary :: Gen a
    shrink :: a -> [a]
\end{lstlisting}
represents types that have generators (the \cdh{arbitrary} function) and,
optionally, shrinkers (the \cdh{shrink} function) defined.

\subsection{Cost analysis for call-by-need}

As one of the various evaluation strategies for functional programs,
call-by-need features demand-driven evaluation and sharing of previously computed values.
These features are classically viewed through the perspective of thunking computations and memoizing results
as in the standard natural semantics~\citep{Launchbury1993Natural},
or modelled as nondeterministic choices between evaluating and skipping parts of computations
as in the Clairvoyance Semantics~\citep{HackettH2019Call,LiXW2021Reasoning}.

The Memorist Semantics we recently proposed~\citep{LiLSR2026Memorist}
is a cost semantics for call-by-need evaluation based on tracking the creation
of unevaluated expressions (thunks) and their subsequent evaluation as needed.
If needed, each thunk is evaluated to \emph{weak head normal form} (WHNF),
which exposes only the outermost constructor of the result,
with its arguments expressed as thunks to be evaluated only when needed.
Computation cost can then be simply modelled as a count of the thunks that ultimately need to be evaluated.
This approach gives an identity to each thunk, using that identity to track dependencies among thunks, as well as the thunks that are evaluated to produce each part of the ultimate value of the expression.
The Memorist approach treats the dependencies of a thunk or part of a computed value as a \emph{set} of thunks,
thereby avoiding repeatedly counting the evaluation of a thunk whose value is used multiple times during the computation.

\subsection{Property-based testing of lazy evaluation cost} \label{sec:background--pbt-lazy-cost}

Since property-based testing runs programs on randomly generated inputs,
a simple way to test properties involving cost bounds (where cost is modelled by execution steps)
is to count the number of steps during execution.
In a functional programming language like Haskell, this can be implemented
using a counter monad~\citep{GibbonsH2011Just} such as the following
\begin{lstlisting}[style=Haskell,mathescape]
  class Monad m => $\cdMonadCount$ m where
    $\cdTick$ :: m ()
\end{lstlisting}
that has a \cdhmtx{\cdTick} combinator to increment the count by one.
We insert ticks to explicitly model the incurring of a single cost.
For instance, consider the function \cdh{take} shown below on the left, which
constructs a list by taking the first \cdh{n} elements of a list \cdh{xs}.
It can be translated into a version using a counter monad to compute the cost,
as shown on the right: \\
\begin{minipage}[t]{0.45\textwidth}
\begin{lstlisting}[style=Haskell,style=minipage]
  take :: Int -> [a] -> [a]
  take n xs =
    if 0 < n then
        case xs of
            []     -> []
            (y:ys) -> y : take (n-1) ys
    else []
\end{lstlisting}
\end{minipage}
\hfill
\begin{minipage}[t]{0.52\textwidth}
\begin{lstlisting}[style=Haskell,mathescape,style=minipage]
  take' :: $\cdMonadCount$ m => Int -> [a] -> m [a]
  take' n xs = do
    $\cdTick$
    if 0 < n then
      case xs of
        [] -> return []
        (y:ys) -> do
          zs <- take' (n-1) ys
          return (y:zs)
    else return []
  \end{lstlisting}
\end{minipage} \\
The monad accumulates ticks during execution, from which we can determine the total 
execution cost at the end by inspecting the final accumulated tick count.
While simple, this approach has some shortcomings. 

Firstly, lazy evaluation cost depends not only on the function definition and the input to it,
but also on the demand imposed on the resulting value by subsequent computations.
For instance, consider \cdh{take n xs} for some \cdh{n} and \cdh{xs} where the list \cdh{xs} has more than \cdh{n} elements.
In this case, the computation of \cdh{xs} beyond the first \cdh{n} elements will not be needed
and, under lazy evaluation, will not be performed.
Thus, the cost of the computation that produced the value of \cdh{xs} depends on
the fact that only the first \cdh{n} elements are demanded.
Yet this demand is implicit in that computation; there is no direct way to specify it.

If we compute the cost of such a computation by running the \cdh{MonadCount} monad and extracting the accumulated count,
we find that the cost is the same as that when fully demanding the result.
Implementing this in a lazy language like Haskell does not change this fact,
since the monad, when so implemented, has to compute sequentially to combine the cost,
which forces all parts to be computed, ignoring the demand.

Furthermore, the \cdh{MonadCount} monad fails to work for potentially infinite data structures,
due to the strictness implicitly built into its computation.
Consider the following function \cdh{repeat}, which builds an infinite list from a provided element
by repeatedly consing the element to the produced list:
\begin{lstlisting}[style=Haskell]
  repeat x = x : repeat x
\end{lstlisting}
An important feature of lazy evaluation is that, if only a finite portion of the result is demanded,
computations involving functions such as \cdh{repeat} terminate.
One example is the \cdh{replicate} function:
\begin{lstlisting}[style=Haskell]
  replicate n x = take n (repeat x)
\end{lstlisting}
The computation of \cdh{replicate n x} produces a list of \cdh{n} copies of the element \cdh{x},
provided that \cdh{n} can be computed in finite time.
The counter monad approach presented above cannot be applied to programs such as \cdh{replicate n x},
because it must fully evaluate every part of the program, leading to an infinite computation of \cdh{repeat x}.

To account for partial demand on values flexibly, we can introduce explicit representations of thunks and demand.
For thunks, this can be a data type wrapping the thunked computation.
Demand can be represented as an option over thunks with two alternatives indicating
whether a thunked computation is to be proceeded or skipped, respectively.
This style of representation is quite common in the existing literature.

Constructing a testing framework for cost specifications that incorporates such representations is more challenging,
especially when we wish to test functions such as \cdh{replicate}.
There are some cost semantics for call-by-need in recent works that may serve as a basis,
although they all have their limitations.
The Clairvoyance Monad~\citep{LiXW2021Reasoning} provides a monadic framework
for reasoning about lazy evaluation cost, based on a nondeterministic semantics
treating laziness as choices between evaluating and skipping thunks.
It gives rise to an elegant framework for verification but is not suitable for testing,
since, to handle nondeterminism, it evaluates programs embedded in the monad into \Coq propositions, making it non-executable.
Alternatively, one might consider, for instance, using lists to model nondeterminism,
though this can lead to exponential explosion in time and space consumption in the underlying framework, and thus to performance issues.
The Demand Semantics~\citep{XiaIKCC2024Story} alleviates the issue of nondeterminism
by performing bidirectional evaluations to include a backward inference of demand,
giving rise to a deterministic, executable semantics.
However, the forward direction must proceed eagerly to obtain a fully evaluated value first,
making it inapplicable to functions such as \cdh{repeat} and \cdh{replicate}.
The Clairvoyance and Demand semantics can be unified under a functional logic perspective~\citep{ColtharpLIL2026Unifying},
but implementing this approach in a usual functional language requires more effort
to explicitly encode and control the search strategies,
which are otherwise often built-in features of compilers for functional logic languages.

The Memorist Semantics is another deterministic and executable semantics based on
tracking the creation and dependencies of thunks and their individual cost via annotations.
One distinct characteristic that sets it apart from the Clairvoyance and Demand Semantics is
the separation of the evaluation of a program and the derivation of its lazy evaluation cost according to a given demand.
In the other two semantics, the entire computation must be performed with respect to a single demand
to obtain the lazy evaluation cost for that demand and performed again when the demand varies.
In contrast, in the Memorist Semantics, the computation is performed first along with annotations,
after which one can derive the lazy evaluation cost with respect to a demand
by examining the annotations of the \emph{computed} values to extract and amalgamate
the demanded thunks and their individual computation costs.
With the computed values and annotations cached,
one need not repeat the entire computation for a given program to derive the lazy evaluation cost for different demands.

For \QuickCheck-style testing to work, we need an executable cost semantics
to support running the embedded programs directly,
while taking into account the performance implications arising from
typically having to run a large number of tests in practice.
We thus choose to base our testing framework on the Memorist Semantics.

To facilitate the Memorist approach, however, the original version bases the semantics on eager evaluation,
making it inapplicable to functions involving potentially infinite data structures.
A potential solution is to adopt lazy evaluation in the semantics
while retaining the performance advantage by utilizing memoization.

Nevertheless, as illustrated in~\cref{sec:overview}, we cannot achieve this in a straightforward manner.
Handling thunked computations and thunk naming requires extra caution;
otherwise, we might assign different names to the same thunk, duplicating the cost,
or force thunks unexpectedly when threading the states of assigned names through computations.

In what follows, we introduce a variant of the Memorist Semantics that retains
explicit modelling of thunks and supports cost specification based on external demand,
while employing a novel naming scheme to handle potentially infinite data structures.
We build a testing interface by running programs translated into this semantics and extending \QuickCheck with additional combinators,
thereby facilitating the testing of a large class of programs that involve potentially infinite data structures.

\section{Overview}\label{sec:overview}

We first give an overview of the key ideas underlying the Memorist Semantics and
how it can be used to infer lazy evaluation cost.
To keep track of the cost of each part of a computation, thunks are explicitly modelled in the semantics.
For each thunk and output value of the computation, the semantics tracks, during evaluation,
the \emph{individual computation cost} incurred by forcing the computation of the thunk
and the \emph{usage set} of the thunk, \ie~the set of (names of) thunks that must be forced to compute this thunk.
Both the cost and usage set account only for the work that is needed for computing
the outermost constructor of the thunk's value without forcing any nested thunks.

In particular, the semantics annotates the thunk and the value it produces with a pair of a cost and a usage set.
The usage set that annotates a thunk or value captures the minimal set of thunks
that must be computed to produce just that part of the value.
Since the semantics collects thunk names as sets, no thunk is counted twice.
Hence, the resulting cost coincides with the lazy evaluation cost.

We encode the Memorist Semantics in Haskell using monads,
which provide a simple interface that facilitates property-based testing of lazy cost bounds for Haskell functions.
A simple counter monad fails on computations over potentially infinite data structures,
so we must be cautious to avoid accidentally forcing the computations to be strict.
As we show below, merely avoiding adding up cost strictly during computations is not sufficient.
The original version of the Memorist Semantics~\citep{LiLSR2026Memorist} does not address this problem.
We first present our Haskell implementation of the original semantics,
which exposes the problem, and then present our solution.

The Memorist Semantics is based on explicitly modelling thunks and
tracking their cost-related information in their annotations.
We model thunks here via the \cdhmtx{\cdThunk} type below,
which consists of a unique name \cdhmtx{\cdThName}, the thunked computation $a$, and its annotation \cdhmtx{\cdAnnot}.
\begin{lstlisting}[style=Haskell,mathescape]
  data $\cdThunk$ a = $\cdThunk$ $\cdThName$ a $\cdAnnot$
\end{lstlisting}
We return to thunk names \cdhmtx{\cdThName} later, illustrating that the choice of representation
is critical for programs over potentially infinite data structures,
and introducing our \ancestralThunkNaming as a solution.

An annotation \cdhmtx{\cdAnnot} consists of a cost of type \cdhmtx{\cdCost},
represented as an \cdh{Integer}, and a usage set of type \cdhmtx{\cdUSet}.
A usage set records the thunks used to compute the value of the annotated thunk.
Using sets removes duplication of thunks.
To simplify the implementation, usage sets contain not only the names of used thunks,
but also the cost annotations to each of these thunks.
\begin{lstlisting}[style=Haskell,mathescape]
  data $\cdAnnot$ = $\cdAnnot$ { $\cdAnCost$ :: $\cdCost$, $\cdAnUsage$ :: $\cdUSet$ }
  
  newtype $\cdCost$ = $\cdCost$ Integer
  
  cplus :: $\cdCost$ -> $\cdCost$ -> $\cdCost$
  cplus ($\cdCost$ n) ($\cdCost$ m) = $\cdCost$ (n + m)
  
  data $\cdNameCost$ = $\cdNameCost$ $\cdThName$ $\cdCost$
  type $\cdUSet$ = Set $\cdNameCost$
\end{lstlisting}
In Memorist evaluations, the annotation of a thunk is never modified by subsequent computations.
Hence, no usage set contains the same thunk name with two different costs.
Annotations have a zero element \cdhmtx{\cdAnnotZero}, representing an empty annotation
with zero cost and an empty usage set, and an addition operation \cdhmtx{\cdAnnotAdd},
that combines two annotations by summing the costs and taking the union of the usage sets.
Note that \cdhmtx{\cdAnnot} forms a monoid.
\begin{lstlisting}[style=Haskell, mathescape]
  $\cdAnnotZero$ = $\cdAnnot$ ($\cdCost$ 0) empty
  $\cdAnnotAdd$ ($\cdAnnot$ c s) ($\cdAnnot$ c' s') = $\cdAnnot$ (c `$\cdCplus$` c') (s `union` s')
\end{lstlisting}

We represent computations under the Memorist Semantics as a monad.
First and foremost, a computation produces an annotated value.
Binding steps of a computation combine the output annotations using the function \cdhmtx{\cdAnnotAdd}.
The \cdhmtx{\cdAnnotated} monad defined below captures this. Note that \cdhmtx{\cdAnnotated} is itself a writer monad.
In addition, \cdhmtx{\cdAnnotT} transforms a monad into one that produces annotated values.
\begin{lstlisting}[style=Haskell,mathescape]
  data $\cdAnnotated$ a = $\cdAnnotated$ { $\cdAnnotatedValue$ :: a, $\cdAnnotatedAnnot$ :: $\cdAnnot$ }
  
  instance Functor $\cdAnnotated$ where
    fmap f ($\cdAnnotated$ x a) = $\cdAnnotated$ (f x) a
  instance Applicative $\cdAnnotated$ where
    pure x = $\cdAnnotated$ x $\cdAnnotZero$
    $\cdAnnotated$ f a <*> $\cdAnnotated$ x a' = $\cdAnnotated$ (f x) (a `$\cdAnnotAdd$` a')
  instance Monad $\cdAnnotated$ where
    ($\cdAnnotated$ x a) >>= k = let r = k x in r {$\cdAnnotatedAnnot$ = a `$\cdAnnotAdd$` $\cdAnnotatedAnnot$ r}
  
  newtype $\cdAnnotT$ m a = $\cdAnnotT$ { $\cdRunAnnotT$ :: m ($\cdAnnotated$ a) }
\end{lstlisting}

For flexibility, we define a class \cdhmtx{\cdMonadAnnot} for monads that work with annotated values.
It has two operations: \cdhmtx{\cdAnnotate} returns the given pure value in the monad while carrying the given annotation in the monad output;
\cdhmtx{\cdWrapA} creates an \cdhmtx{\cdAnnotated} value from the computation result
along with the annotation accumulated in the monad output so far,
and returns the \cdhmtx{\cdAnnotated} as the new computation value,
resetting the output annotation to the empty annotation.
\begin{lstlisting}[style=Haskell,mathescape]
  class Monad m => $\cdMonadAnnot$ m where
    $\cdAnnotate$ :: a -> $\cdAnnot$ -> m a
    $\cdWrapA$ :: m a -> m ($\cdAnnotated$ a)
\end{lstlisting}
In particular, both \cdhmtx{\cdAnnotated} and \cdhmtx{\cdAnnotT} are instances of this class: \\
\begin{minipage}[t]{.4\textwidth}
\begin{lstlisting}[style=Haskell,mathescape,style=minipage]
  instance $\cdMonadAnnot$ $\cdAnnotated$ where
    $\cdAnnotate$ = $\cdAnnotated$
    $\cdWrapA$ = pure
\end{lstlisting}
\end{minipage}
\hfill%
\begin{minipage}[t]{.55\textwidth}
\begin{lstlisting}[style=Haskell,mathescape,style=minipage]
  instance Monad m => $\cdMonadAnnot$ ($\cdAnnotT$ m) where
    $\cdAnnotate$ x = $\cdAnnotT$ . pure . $\cdAnnotate$ x
    $\cdWrapA$ = $\cdAnnotT$ . fmap $\cdWrapA$ . $\cdRunAnnotT$
\end{lstlisting}
\end{minipage} \\

The key to the Memorist Semantics is the handling of explicit thunking and forcing,
which are captured by the operations \cdhmtx{\cdLazy} and \cdhmtx{\cdForce} respectively.
We define the \cdhmtx{\cdMonadMemorist} class for Memorist-style monads
operating over annotated values that provide at least these two operations.
The \cdhmtx{\cdLazy} combinator creates a thunk. It assigns the thunk a name and
calculates the annotation of the thunk's cost and usage information.
Its precise semantics is subtle, and we will come back to it briefly.
The \cdhmtx{\cdForce} combinator forces a thunk, exposing its computation value, and recording its thunk usage.
The name of the forced thunk, together with every name in the thunk’s usage set,
is added to the usage set of the current computation’s output.
The definition of \cdhmtx{\cdForce} below expresses this directly,
using the function \cdhmtx{\cdUseThunk} that returns the thunked value paired with its usage set.
The operation \cdhmtx{\cdTick} models a computation of cost~$1$.
The expression \cdhmx{$\cdFromCost\ \cdOnetick$} in the definition returns
an annotation of cost~$1$ and an empty usage set.
\begin{lstlisting}[style=Haskell,mathescape]
  class $\cdMonadAnnot$ m => $\cdMonadMemorist$ m where
    $\cdLazy$ :: m a -> m ($\cdThunk$ a)

    $\cdForce$ :: $\cdThunk$ a -> m a
    $\cdForce$ t = let (x, u) = $\cdUseThunk$ t in $\cdAnnotate$ x ($\cdAnnot$ ($\cdCost$ 0) u)

    $\cdTick$ :: m ()
    $\cdTick$ = $\cdAnnotate$ () ($\cdFromCost$ $\cdOnetick$)
  
  $\cdUseThunk$ :: $\cdThunk$ a -> (a, $\cdUSet$)
  $\cdUseThunk$ ($\cdThunk$ n x a) = (x, insert ($\cdNameCost$ n ($\cdAnCost$ a)) $\$$ $\cdAnUsage$ a)
\end{lstlisting}
Moreover, we need to keep track of the names assigned, which we model as a specialized state of computations.
In particular, the class \cdhmtx{\cdMSt} is intended to describe such a state,
with the function \cdhmtx{\cdInitstate} returning the initial state that records the initial name to assign,
and \cdhmtx{\cdToThName} returning a \cdhmtx{\cdThName} from the given state.
\begin{lstlisting}[style=Haskell,mathescape]
  class $\cdMSt$ a where
    $\cdInitstate$ :: a
    $\cdToThName$ :: a -> $\cdThName$
\end{lstlisting}
A \MemoristMonad is thus a writer monad producing annotations as output
alongside the computed value over a state monad tracking the names assigned,
with a few additional combinators to express thunking, forcing, and cost incrementing.
This general description is captured by the class \cdhmtx{\cdClassMemorist} below.
We also define a helper \cdhmtx{\cdMemoristBaseT}, so that a fully defined \MemoristMonad
is essentially an instantiation of this helper obtained by specializing the state
according to how thunk names are represented and defining the \cdhmtx{\cdLazy} combinator.
\begin{lstlisting}[style=Haskell,mathescape]
  class ($\cdMSt$ s, $\cdMonadMemorist$ m) => $\cdClassMemorist$ s m | m -> s where
    $\cdRunMemorist$ :: m a -> s -> ($\cdAnnotated$ a, s)
  
  newtype $\cdMemoristBaseT$ s m a = $\cdMemoristBaseT$ { $\cdRunMemoristBaseT$ :: $\cdAnnotT$ (StateT s m) a }
\end{lstlisting}
Later, we will see that the original Memorist Semantics and our variant can
technically be defined as two implementations of the \cdhmtx{\cdMemoristBaseT}.
The differences in the implementations capture exactly the different schemes in
how explicit thunking and thunk naming is handled in the two semantics.

\subsection{Representing a data structure}

For a lazy data structure, the arguments to a data constructor are typically thunked as well.
We also model these thunks explicitly by embedding the \cdhmtx{\cdThunk} data structures inside.
We call such data structures the \MemoristRepresentation of the original, pure data structures.
For instance, the representation type for lists is defined as
\begin{lstlisting}[style=Haskell,mathescape]
  data $\cdListT$ a = $\cdNilT$ | $\cdConsT$ ($\cdThunk$ a) ($\cdThunk$ ($\cdListT$ a))
\end{lstlisting}
capturing the fact that a list can be computed partially under lazy evaluation,
though accessing it always leads at least to its outermost constructor being computed.
For types like \cdh{Int}, we can use the types themselves directly
since no thunks \emph{inside} the data structure need to be modelled.
These \MemoristRepresentation{}s are generally the data types
on which programs embedded in the \MemoristMonad operate.
The following class \cdhmtx{\cdClassRepr} captures what it means
for a pure type \cdh{a} to have a \MemoristRepresentation defined:
it has a representation type \cdhmx{$\cdTypeRep$ a} and methods \cdhmtx{\cdReprM}
and \cdhmtx{\cdAbstract} to lift a value of this type to its representation and
abstract the representation back to the pure value, respectively.
Note that \cdhmtx{\cdReprM} works on the monadic level because
names for thunks in the representation (if any) must be properly tracked.
\begin{lstlisting}[style=Haskell,mathescape]
  class $\cdClassRepr$ a where
    type $\cdTypeRep$ a
    $\cdReprM$ :: $\cdClassMemorist$ s m => a -> m ($\cdTypeRep$ a)
    $\cdAbstract$ :: $\cdTypeRep$ a -> a
\end{lstlisting}
For any type \cd{a} to belong to this typeclass, the definitions should satisfy the property that
abstracting the representation of a value \cd{v} of this type gives back \cd{v} itself.
That is, for any initial state \cd{s},
\begin{lstlisting}[mathescape]
  $\cdAbstract$ ($\cdAnnotatedValue$ (fst ($\cdRunMemorist$ ($\cdReprM$ v) s))) == v
\end{lstlisting}
Moreover, given any \MemoristRepresentation{} \cd{z} of some value of this type \cd{a},
reconstructing the representation of the abstraction of \cd{z} should
yield the same result as \cd{z} up to differences in the thunk names.
Additionally, since the purpose of this pair of functions is mainly to
translate between a value and its \MemoristRepresentation,
it is expected that no extra ticks or thunk dependencies are introduced in the process of lifting;
as a result, every thunk in the resulting representation should be annotated with the empty annotation.

As an example, we define the \MemoristRepresentation of lists as follows.
The \cdhmtx{\cdThunkVal} function in the definition extracts the value inside a thunk.
\begin{lstlisting}[style=Haskell,mathescape]
  instance $\cdClassRepr$ a => $\cdClassRepr$ [a] where
    type $\cdTypeRep$ [a] = $\cdListT$ ($\cdTypeRep$ a)

    $\cdReprM$ [] = return $\cdNilT$
    $\cdReprM$ (x:xs) = $\cdConsT$ <$\$$> $\cdLazy$ ($\cdReprM$ x) <*> $\cdLazy$ ($\cdReprM$ xs)

    $\cdAbstract$ $\cdNilT$ = []
    $\cdAbstract$ ($\cdConsT$ tx txs) = $\cdAbstract$ ($\cdThunkVal$ tx) : $\cdAbstract$ ($\cdThunkVal$ txs)
\end{lstlisting}

\subsection{A closer look at modelling of thunking and thunk names} \label{sec:overview--thunk-name-nat}

Now we examine the definitions of thunk names \cdhmtx{\cdThName} and the \cdhmtx{\cdLazy}
combinator to complete the monadic implementation of the Memorist Semantics.
In the original version of the Memorist Semantics,
thunk names are straightforwardly represented using natural numbers (\cdh{Int}s here for simplicity).
Thus, the monad \cdhmtx{\cdMemoristBasicM} capturing the full semantics is
a specialization of the above \cdhmtx{\cdMemoristBaseT} to one that
tracks the next name to be assigned as an \cdh{Int} in its state,
with the initial name (\ie~the initial state \cdhmtx{\cdInitstate}) being 0.
Subsequent names increment the previous ones.
We show the definition below.
The \cdhmtx{\cdToThName} function requires knowing how the \cdhmtx{\cdThName} type is defined,
which we leave to \cref{sec:overview--ant} where the details are explained.
It has a function \cdhmtx{\cdThNameFromInt} of type \cdhmx{Int -> $\ \cdThName$}
defined to convert a plain \cdh{Int} into a \cdhmtx{\cdThName}. \\
\begin{minipage}[t]{.5\textwidth}
\begin{lstlisting}[style=Haskell,mathescape,style=minipage]
  newtype $\cdMemoristBasicT$ m a =
    $\cdMemoristBasicT$ ($\cdMemoristBaseT$ Int m a)
  type $\cdMemoristBasicM$ = $\cdMemoristBasicT$ Identity
\end{lstlisting}
\end{minipage}
\hfill%
\begin{minipage}[t]{.4\textwidth}
\begin{lstlisting}[style=Haskell,mathescape,style=minipage]
  instance $\cdMSt$ Int where
    $\cdInitstate$ = 0
    $\cdToThName$ = $\cdThNameFromInt$
\end{lstlisting}
\end{minipage} \\

The definition of the \cdhmtx{\cdLazy} combinator follows directly from the original version,
in which the evaluation is based on eager evaluation.
The computation that would be thunked initially in a lazy evaluation is executed immediately,
from which we obtain the value and the cost and the thunk usage of this computation.
An explicit representation of the thunk, \ie~the \cdhmtx{\cdThunk} data structure,
is created to represent this thunked computation, which is assigned a unique name and annotated with the cost and usage information.
The definition below captures this key idea: \\
\begin{minipage}[t]{.4\textwidth}
\begin{lstlisting}[style=Haskell,mathescape,style=minipage]
  $\cdLazy$ :: m a -> m ($\cdThunk$ a)
  $\cdLazy$ m = do
    $\cdAnnotated$ x a <- $\cdWrapA$ m
    n <- $\cdGenNameBasic$
    return $\$$ $\cdThunk$ n x a
\end{lstlisting}
\end{minipage}
\hfill%
\begin{minipage}[t]{.5\textwidth}
\begin{lstlisting}[style=Haskell,mathescape,style=minipage]
  $\cdGenNameBasic$ :: Monad m => $\cdMemoristBasicT$ m $\cdThName$
  $\cdGenNameBasic$ = do
    n <- $\cdMemoristBasicT$ get
    $\cdMemoristBasicT$ $\$$ put $\$$ n + 1
    return $\$$ $\cdToThName$ n
\end{lstlisting}
\end{minipage} \\

Here the computation in the monad \cdh{m} is run first.
The \cdhmtx{\cdWrapA}, introduced above, returns the computed value and
the output annotation as an \cdhmtx{\cdAnnotated} value, making the annotation
directly accessible while resetting the output annotation in the context to the empty annotation.
The \cdhmtx{\cdGenNameBasic} combinator generates the new name for the thunk by
obtaining the current index (an \cdh{Int}) from the monad state while incrementing the index in the state.
Finally, a \cdhmtx{\cdThunk} data structure containing the generated name and
the value and annotation obtained from computing \cdh{m} is created and returned,
representing the entire thunked computation.

With all essential components defined, we are ready to represent a function or program in this monad.
Consider the \cdh{take} function on lists presented in \cref{sec:background--pbt-lazy-cost}.
This can be translated as follows.
\begin{lstlisting}[style=Haskell,mathescape]
  $\cdTakeM$ :: $\cdThunk$ Int -> $\cdThunk$ ($\cdListT$ a) -> $\cdMemoristBasicM$ ($\cdListT$ a)
  $\cdTakeM$ tn txs = do
    $\cdTick$
    n <- $\cdForce$ tn
    if 0 < n then do
      xs <- $\cdForce$ txs
      case xs of
        $\cdNilT$         -> return $\cdNilT$
        $\cdConsT$ ty tys -> do
          tn1 <- $\cdLazy$ $\$$ return (n - 1)
          tzs <- $\cdLazy$ $\$$ $\cdTakeM$ tn1 tys
          return $\$$ $\cdConsT$ ty tzs
    else return $\cdNilT$
\end{lstlisting}
In the translation, the thunking and forcing are done explicitly via
the \cdhmtx{\cdLazy} and \cdhmtx{\cdForce} combinators,
although in practice they are clearly guided by the types of the data.
We insert a \cdhmtx{\cdTick} at the start of the function body to incur a cost of 1.

Running \cdhmtx{\cdTakeM} on concrete input and an initial state (\eg~\cdhmtx{\cdInitstate})
gives the computation result in the \MemoristRepresentation type of lists along with its annotations,
from which we can derive the lazy evaluation cost.
This allows us to specify and test a cost bound for \cdh{take}, such as
\begin{lstlisting}[mathescape]
  $\cdQCTakeBound$ = quickCheck (prop :: Int -> [Int] -> Property)
    where prop n xs = $\cdFromPureTwo$ $\cdTakeM$ n xs `$\cdUpperboundby$` \_ _ -> 1 + max 0 n
\end{lstlisting}
Here the property \cdh{prop} states that the cost of running \cdh{take} on
a number \cdh{n} and a list \cdh{xs} is upper-bounded by $1 + \max{(0,n)}$.
The \cdhmtx{\cdFromPureTwo} function takes a translated binary function and its two arguments in pure types,
lifts the arguments to their \MemoristRepresentation{}s, and returns the function application in the \MemoristMonad.
The \cdhmtx{\cdUpperboundby} function takes a program in the \MemoristMonad and a cost specification
and returns a \QuickCheck \cdh{Property} asserting that the cost specification is
an upper bound on the cost incurred by evaluating the program lazily.
We defer the details of cost derivation and of our testing interface to \cref{sec:interface}.

Running \QuickCheck on this property passes all tests generated, as desired.
Note that we have designed our framework so that we need to consider only
the cost of the work performed by the function itself.
That is, we need not consider the cost that may have been incurred when producing the input to the function.
This aligns with our usual informal analysis, such as claiming the time complexity
of \cdh{take} as linear in the number of elements to be taken.
For \cdh{take}, a more precise upper bound is typically considered as
\begin{lstlisting}[mathescape]
  quickCheck $\$$ \n (xs :: [Int]) ->
    $\cdFromPureTwo$ $\cdTakeM$ n xs `$\cdUpperboundby$` \_ _ -> min (1 + max 0 n) (length xs + 1)
\end{lstlisting}
that takes into account the cases where the number \cd{n} is larger than the length of the input list.
However, we should be cautious with such a claim in a lazy language like Haskell.
In general, the input list to \cdh{take} can be infinite.
Meanwhile, the \cdh{length} function is strict in its argument and
\cdh{min} requires both of its arguments to be fully evaluated to \cdh{Int} values,
causing the test to hang.
For now, the above definition is fine and passes all tests when we run it,
though this is because the default generator for lists always produces lists of finite length.

\subsection{Extension to potentially infinite data structures}\label{sec:overview--ant}

Now consider the function \cdh{replicate} presented in \cref{sec:background--pbt-lazy-cost}.
As before, testing a cost specification requires translating its definition
and that of \cdh{repeat}, which it invokes internally, into the \MemoristMonad.
The translation is presented below. \\
\begin{minipage}[t]{.45\textwidth}
\begin{lstlisting}[style=Haskell,mathescape,style=minipage]
  $\cdRepeatM$ :: $\cdThunk$ a -> $\cdMemoristBasicM$ ($\cdListT$ a)
  $\cdRepeatM$ tx = do
    $\cdTick$
    txs <- $\cdLazy$ $\$$ $\cdRepeatM$ tx
    return $\$$ $\cdConsT$ tx txs
\end{lstlisting}
\end{minipage}
\hfill%
\begin{minipage}[t]{.55\textwidth}
\begin{lstlisting}[style=Haskell,mathescape,style=minipage]
  $\cdReplicateM$ :: $\cdThunk$ Int -> $\cdThunk$ a -> $\cdMemoristBasicM$ ($\cdListT$ a)
  $\cdReplicateM$ tn tx = do
    $\cdTick$
    txs <- $\cdLazy$ $\$$ $\cdRepeatM$ tx
    $\cdTakeM$ tn txs
\end{lstlisting}
\end{minipage} \\

Due to the inherent laziness of Haskell, the Memorist Semantics implemented through
the \MemoristMonad in Haskell is already a lazy variant.
Nevertheless, it would hang if we tried to test a cost specification for \cdh{replicate}.
The problem is that the model of naming requires global knowledge of every name
that could ever be assigned so far regardless of the actual demand.
To determine the name of a thunk produced during the computation of \cdh{repeat},
one must know the previous name which, under the current model, is assigned to
the thunk that computes the next cons-cell in the infinite list after the current one.
Consequently, although evaluating \cdh{replicate} requires computing only the
first few cons-cells of the infinite list produced by \cdh{repeat},
the entire computation sequences inevitably forces the naming of every thunk
created by \cdhmtx{\cdRepeatM}, resulting in evaluating infinitely many thunks.
Therefore, to extend this approach to terminating functions or programs
involving potentially infinite data structures, we need to reconsider
how names are modelled in the semantics.

The key to our solution is to make names and their assignment align with the laziness of evaluation.
If we skip a thunked computation \cdh{m}, naming should also be skipped for every thunk
that might be created inside the computation of \cdh{m}, and the names of
subsequent thunks outside \cdh{m} should not depend on the state of names inside \cdh{m}.
Based on this insight, our solution is to adopt a different thunk naming scheme
in which names are no longer a count of all previous thunks created in eager evaluation.
Instead, we give each thunk a compound name comprising the path from the root thunk to it.
That is, each thunk is assigned the name of its parent thunk with a single number
prepended that records its position in the order of thunk creation in the expression
that created it.
This ensures that the name of a thunk depends only on the names of its parent
and sibling thunks created earlier, if any.
We encode this in Haskell as a specialized nonempty sequence of \cdh{Int}s:
\begin{lstlisting}[style=Haskell,mathescape]
  data $\cdThName$ = $\cdThName$ (NonEmpty Int)
\end{lstlisting}
where \cdh{NonEmpty} is the standard type for nonempty lists,
with \cdhx{x :| xs} constructing a nonempty list by specifying
its head \cdh{x} and its tail \cdh{xs} as a regular list.
We define two operators, \cdhmtx{\cdNNext} and \cdhmtx{\cdNShift}, for thunk names,
one incrementing the index at the current level (\ie~the newest number in the sequence)
and the other shifting the name to the next level:
\begin{lstlisting}[style=Haskell,mathescape]
  $\cdNNext$ :: $\cdThName$ -> $\cdThName$
  $\cdNNext$ ($\cdThName$ (n :| ns)) = $\cdThName$ $\$$ (n + 1) :| ns

  $\cdNShift$ :: $\cdThName$ -> $\cdThName$
  $\cdNShift$ ($\cdThName$ n) = $\cdThName$ $\$$ cons 0 n
\end{lstlisting}

Accordingly, an \cdh{Int} alone is not sufficient as the state for keeping track of assigned names.
We instead use \cdhmtx{\cdThName} directly as the state.
The \MemoristMonad is thus defined as \\
\begin{minipage}[t]{.55\textwidth}
\begin{lstlisting}[style=Haskell,mathescape,style=minipage]
  newtype $\cdMemoristAltT$ m a =
    $\cdMemoristAltT$ ($\cdMemoristBaseT$ $\cdThName$ m a)
  type $\cdMemoristAltM$ = $\cdMemoristAltT$ Identity
\end{lstlisting}
\end{minipage}
\hfill%
\begin{minipage}[t]{.4\textwidth}
\begin{lstlisting}[style=Haskell,mathescape,style=minipage]
  instance $\cdMSt$ $\cdThName$ where
    $\cdInitstate$ = $\cdThName$ (0 :| [])
    $\cdToThName$ = id
\end{lstlisting}
\end{minipage} \\[1ex]
We also need to adapt the \cdhmtx{\cdLazy} combinator to this new scheme: \\
\begin{minipage}[t]{.58\textwidth}
\begin{lstlisting}[style=Haskell,mathescape,style=minipage]
  instance Monad m => $\cdMonadMemorist$ ($\cdMemoristAltT$ m) where
    $\cdLazy$ m = do
      $\cdAnnotated$ x a <- $\cdEnclose$ m
      n <- $\cdGenNameAlt$
      return $\$$ $\cdThunk$ n x a

  $\cdGenNameAlt$ :: Monad m => $\cdMemoristAltT$ m $\cdThName$
  $\cdGenNameAlt$ = do
    n <- $\cdMemoristBaseT$ get
    $\cdMemoristBaseT$ $\$$ put $\$$ $\cdNNext$ n
    return n
\end{lstlisting}
\end{minipage}
\hfill%
\begin{minipage}[t]{.4\textwidth}
\begin{lstlisting}[style=Haskell,mathescape,style=minipage]
  $\cdEnclose$ :: Monad m => $\cdMemoristAltT$ m a
          -> $\cdMemoristAltT$ m ($\cdAnnotated$ a)
  $\cdEnclose$ m = do
    n <- get
    put $\$$ $\cdNShift$ n
    xa <- $\cdWrapA$ m
    put n
    return xa
\end{lstlisting}
\vspace{5ex}
\end{minipage} \\

On the surface, we are essentially wrapping the computation \cdh{m} in a new thunk
whose name is generated as the ``next'' name recorded in the state, just as before.
However, the key difference lies in how naming and the state of names are handled
when evaluation steps inside \cdh{m} through the auxiliary operator \cdhmtx{\cdEnclose}.
Two operations are performed: first, we store the state immediately
before computing \cdh{m} and restore it after computing \cdh{m};
second, after storing the state, we shift the name in the state to the next level
via \cdhmtx{\cdNShift}, so that every thunk inside \cdh{m} has a name at a deeper level.
For instance, if the state is \cdhmtx{\cdThNameCstr{0}{}} at the start of computing \cdhm{$\cdLazy$ m},
then, before stepping inside \cdh{m}, we shift it to \cdhmtx{\cdThNameCstr{0}{0}},
ensuring that the next thunk encountered \emph{inside} the computation of \cdh{m} is assigned this new name.
After the computation of \cdh{m} returns, the state is restored to \cdhmtx{\cdThNameCstr{0}{}},
so that the name assigned to the outermost thunk created by \cdhm{$\cdLazy$ m} is exactly \cdhmtx{\cdThNameCstr{0}{}}.
We also increment the name at the same level when generating the name for this thunk;
accordingly, in subsequent computation outside \cdhm{$\cdLazy$ m},
thunk names are assigned starting from \cdhmtx{\cdThNameCstr{1}{}}.

In this way, the name state outside a thunk never depends on names assigned to thunks nested inside that thunk,
thus avoiding the need to force the thunk merely to determine the next name to assign outside it.
Combined with lazy evaluation in the semantics,
this approach solves the issue of handling potentially infinite data structures that arises in the original version.
We also note that, apart from adopting the new naming scheme,
the laziness of thunk creation itself plays an additional important role.
Recall that a thunk, modelled as a \cdhmtx{\cdThunk} data structure,
consists of the thunk name, the wrapped computation, and the annotation.
When a thunk is created at \cdhmtx{\cdLazy}, we must ensure that it is created lazily,
so that the thunked computation and the annotation need not be computed immediately;
otherwise, the entire computation would again be forced to be eager.
This is straightforward in Haskell since it is fully lazy.
An implementation in a different language may need to explicitly introduce laziness in this part of the framework.
Aside from the above changes, the \cdhmtx{\cdForce} and other combinators remain unchanged.

This framework leverages the laziness of the host language (Haskell here)
to achieve laziness in cost computation.
Since the goal is to \emph{test} the execution cost of a program written in a
lazy language, it is reasonable to rely on a lazy host language.
The framework is applicable to any lazy language that supports monads.

With the revised monad, the definitions of \cdh{takeM}, \cdh{repeatM},
and \cdh{replicateM} presented earlier all work unchanged.
As an example, we specify the following property asserting that the
cost of \cdh{replicate} is linear in the number \cdh{n} of replications,
which successfully passes all tests:
\begin{lstlisting}[mathescape]
  quickCheck $\$$ \(n :: Int) (x :: Int) ->
    $\cdFromPureTwo$ $\cdReplicateM$ n x `$\cdUpperboundby$` \_ _ -> 2 + 2 * max 0 n
\end{lstlisting}
By employing the new naming scheme in addition to building on a lazy host language,
both naming a thunk and executing the thunked computation happen on demand.
In particular, evaluating an application of \cdhmtx{\cdReplicateM} no longer requires
evaluating and naming the infinitely many thunks that could potentially be created
by \cdhmtx{\cdRepeatM}, leading to successful termination of the computation.

\section{Formalization}\label{sec:formalisation}

To raise confidence in the \ancestralThunkNamingAbbr naming,
we have mechanized the variant semantics in \RocqAKACoq
(source available in the accompanying artifact).
The development has two parts.
We first define the variant semantics on the same language on which the original
Memorist Semantics~\citep{LiLSR2026Memorist} is defined,
and show the soundness and lazy cost correctness of the variant semantics with
respect to the original one.
This language is first-order, with Booleans, thunks, pairs, and lists, and with no function type;
its only recursion is a primitive \cdh{foldr} whose body is an open term.
The second part of the mechanization handles corecursion.
Specifically, we provide a separate model of corecursive producers such as \cdh{repeat},
in which a producer is unfolded only as far as a given demand requires.

For the first part, we show that the soundness and lazy cost correctness results
for the original Memorist Semantics carry over to our variant.
The original semantics is proved sound and cost-correct with respect to the Clairvoyance Semantics
for the above language~\citep{LiLSR2026Memorist},
based on which we establish the correctness of our variant.
In our mechanization of the variant semantics,
thunk names are formalized as the non-empty paths of integers described in \cref{sec:overview},
with \cdhmtx{\cdNNext} incrementing the index at the current level and \cdhmtx{\cdNShift} descending one level.
One key aspect is the freshness of names assigned during thunk creation.
In the mechanization of the original semantics, freshness is ensured structurally
since evaluation derives names directly from the monotonically growing size of the context.
For us, however, names are computed according to the method described earlier,
namely by incrementing the index at the current level
while the thunk body is evaluated with names at a deeper level.
This involves incrementing the index, shifting the level, and resuming at the previous level.
Accordingly, freshness is no longer structural and becomes a proof obligation.
Fortunately, freshness can be derived straightforwardly from two lemmas about the naming method.
First, the names allocated by a computation are pairwise distinct,
so a usage set can never conflate two thunks and undercount costs.
Second, every name allocated inside a thunk named \cdh{m} lies strictly beneath \cdh{m} in the path order.
The second lemma formalizes the demand-independence of names:
a thunk's body and its continuation allocate into disjoint regions of the name space,
so skipping an unused thunk cannot perturb the names assigned anywhere else.

We relate our variant to the Memorist semantics using a simulation up to thunk renaming.
\begin{theorem}[Simulation]\label{thm:ant-sim}
  Suppose the variant and the original semantics both evaluate a term $t$
  from configurations related by an injective renaming $f$ of thunk names.
  Then $f$ extends to an injective renaming $f'$ under which the two computed values
  correspond and the two usage sets correspond, the two annotation maps agree entry-wise
  (\ie~corresponding thunks carry equal costs and corresponding usage sets),
  and the two costs are equal.
\end{theorem}
\Cref{thm:ant-sim} is what transfers the soundness and cost correctness results of the
Memorist Semantics, established against the Clairvoyance Semantics, to our \ancestralThunkNamingAbbr variant.

The language above is finite: its terms are defined inductively,
so it cannot express functions such as \cdh{repeat} directly.
We thus model corecursive producers separately.
A demand is represented as a finite list of flags indicating how many cons-cells of the produced colist
are forced and which of their elements are needed,
and a producer is unfolded by structural recursion on that demand,
yielding a finite approximation of the actual result whose unexplored tail is represented as $\bot$.
The development uses no coinductive types.
Generally speaking, we are concerned with cases in which a finite prefix of a produced result is demanded,
since otherwise the computation would run indefinitely,
for which it is not interesting to specify a time cost.
The lazy cost is therefore defined only relative to such a finite demand.
In other words, demand plays a role similar to fuel, which is a finite resource
that limits the number of evaluation steps a program is allowed to take.
For this model, we prove that the aggregated cost of producing the cells meeting a demand
is exactly the cost of the cells exposed by the demand,
independently of the infinite remainder.
In particular, when specialized to \cdh{repeat}, we show that exposing $k$ cells costs $k$.
Combining this with the result about the cost of \cdh{take},
we prove that the cost of replicating an item $n$ times ($n\geq0$)
with \cdh{replicate} is bounded by $2n+2$.
In particular, \cdh{take} consumes $n$ cells produced by \cdh{repeat},
for which the production of \cdh{repeat} costs $n$, while
\cdh{take} costs $n+1$ to construct the final list, and
\cdh{replicate} itself incurs an extra tick at the outermost level.
Generalizing to arbitrary \cdh{Int}, the bound is essentially
what we have previously tested in \cref{sec:overview--ant}.

We also prove \emph{demand coherence}: enlarging a demand only extends the computed value,
while leaving every annotation entry already present unchanged and extending the usage set.
Coherence is what ties these finite approximations together,
licensing the recovery of the cost of \emph{any} demand from a single annotated run,
which is precisely the property on which our testing framework relies for efficient testing.
This model shares only the naming discipline and annotation maps with the semantics above and does not interpret its terms.
Integrating the two parts of the mechanization remains open for future work
and would require extending the underlying Clairvoyance formalism to prove full evaluation and cost equivalence.

The Rocq formalization mechanizes the variant Memorist Semantics and the correctness proofs.
The Haskell implementation, on which the testing framework is developed,
is a monadic implementation of this variant semantics.
The correctness results above therefore show that the implementation evaluates correctly
with respect to sound lazy evaluation and infers the correct lazy cost.

\section{Applying Memorist Semantics to Property-Based Testing}\label{sec:interface}

Our main interest in this paper is to test whether the execution cost of
a given function falls within a specified cost bound
and to obtain counterexamples when it does not.
Given a function translated into the \MemoristMonad,
we want to run the function on randomly generated input
and compare the lazy evaluation cost of this computation with the specified cost bound.

\subsection{Modelling demand and deriving lazy evaluation cost}\label{sec:interface--demand-type}

Because call-by-need evaluation is demand-driven, the computation cost of
a function application depends on which part of its value is demanded.
For instance, the cost of appending two lists (\cdh{++} in Haskell)
is linear in the length of the first input and is also linearly bounded
by the number of elements of the resulting list that are demanded.
To allow flexibility in cost specification and testing, we explicitly
model demand for values with data structures that have the same overall shape
as the values and their \MemoristRepresentation{}s,
but with an option on thunks embedded in them to indicate whether
the thunks need to be evaluated.
In particular, following the strategy used in previous work
(\eg~\citep{FonerZL2018Keep,LiXW2021Reasoning,XiaIKCC2024Story}),
we represent demands on thunks and on lists by
\begin{lstlisting}[style=Haskell,mathescape]
  data $\cdThunkDem$ a = $\cdNeed$ a | $\cdSkip$
  data $\cdListD$ a = $\cdNilD$ | $\cdConsD$ ($\cdThunkDem$ a) ($\cdThunkDem$ ($\cdListD$ a))
\end{lstlisting}
Other types can be handled similarly.

As in the original Memorist Semantics, since each thunk has an annotation
recording its individual computational cost and thunk usage, extracting and aggregating
this information according to the demand can provide us with the thunk usage and total cost
of lazily evaluating the program according to that demand.
In general, given a Memorist-evaluated and annotated value along with a demand for it,
this process involves two steps.
First, we collect the names of all the thunks needed according to the demand,
along with the thunk names in their usage set annotations, which record
all the thunks needed to compute the demanded part of the value.
Second, we sum the individual costs annotated to these thunks and
add the cost annotation of the outermost part of the value.

To facilitate this process, we define the \cdhmtx{\cdClassDemand} class
to associate a \MemoristRepresentation type~\cdh{a} with its demand representation type
\cdhmx{$\cdTypeDem$ a} and a method \cdhmtx{\cdUsage} to extract used thunks
according to a demand from a \MemoristRepresentation.
Recall that the \cdhmtx{\cdUSet} type defined previously in \cref{sec:overview} is the type for usage sets.
\begin{lstlisting}[style=Haskell,mathescape]
  class $\cdClassDemand$ a where
    type $\cdTypeDem$ a
    $\cdUsage$ :: a -> $\cdTypeDem$ a -> $\cdUSet$
\end{lstlisting}
As an example, for the thunk type and the list type, we declare
\begin{lstlisting}[style=Haskell,mathescape]
  instance $\cdClassDemand$ a => $\cdClassDemand$ ($\cdThunk$ a) where
    type $\cdTypeDem$ ($\cdThunk$ a) = $\cdThunkDem$ ($\cdTypeDem$ a)

    $\cdUsage$ t ($\cdNeed$ d) = let (x,s) = $\cdUseThunk$ t in s `union` $\cdUsage$ x d
    $\cdUsage$ _ $\cdSkip$     = empty

  instance $\cdClassDemand$ a => $\cdClassDemand$ ($\cdListT$ a) where
    type $\cdTypeDem$ ($\cdListT$ a) = $\cdListD$ ($\cdTypeDem$ a)
    
    $\cdUsage$ ($\cdConsT$ tx txs) ($\cdConsD$ dx dxs) = $\cdUsage$ tx dx `union` $\cdUsage$ txs dxs
    $\cdUsage$ _              _              = empty
\end{lstlisting}

To calculate the lazy evaluation cost from the collected usage set, we define:
\begin{lstlisting}[style=Haskell,mathescape]
  $\cdCalcCost$ :: $\cdClassDemand$ a => $\cdAnnotated$ a -> $\cdTypeDem$ a -> $\cdCost$
  $\cdCalcCost$ x d = $\cdSumcost$ s `$\cdCplus$` $\cdCostAnnot$ x
    where s = $\cdUsage$ ($\cdAnnotatedValue$ x) d `union` $\cdUsageAnnot$ x
\end{lstlisting}
where \cdhmtx{\cdCostAnnot} and \cdhmtx{\cdUsageAnnot} return the cost and usage annotations
from an \cdhmtx{\cdAnnotated} value, respectively,
and \cdhmtx{\cdSumcost} sums the cost annotations in the usage set.

Note that, since the translated programs work on \MemoristRepresentation types,
the input to a function might contain thunks created during previous computations.
Collecting thunk usage and calculating cost in the above way will take these thunks into account,
and thus their individual costs.
This adds the cost of previous computations to that of the current program,
which is typically not what we desire.
Therefore, a more careful treatment should also remove previously created thunks
from the collected usage set before calculating the cost.
Nevertheless, as described later, in our current implementation a test
always starts from a fresh state (\ie~the \cdhmtx{\cdInitstate} state),
takes pure inputs, and performs an automatic transformation of inputs into their \MemoristRepresentation{}s.
Since this is simply lifting the input, thunks created in this transformation process
are not attributed with any cost or thunk usage.
This prevents the problem of including previous computation costs,
even if we do not explicitly remove such thunks from the final usage set.

\subsection{Random generation and shrinking} \label{sec:interface--random-demand}

Property-based testing operates on randomly generated input.
It also shrinks the randomly generated instance that falsifies the given property
to produce a minimized counterexample, if possible.
Given that our approach derives the lazy evaluation cost of a program
based additionally on demand for the resulting value,
there are thus two kinds of random input to be considered in general:
the usual input to the function and the demand for the result.


For the first kind, recall that every \MemoristRepresentation of a type is defined
with a function \cdhmtx{\cdReprM} to translate the pure value into it.
Given any function translated into the \MemoristMonad with input in pure types,
we can simply invoke the translation function to translate the input
into its \MemoristRepresentation right before execution.
We define a few combinators, such as
\begin{lstlisting}[style=Haskell,mathescape]
  $\cdFromPureOne$ :: ($\cdClassMemorist$ s m, $\cdClassRepr$ a) => ($\cdThunk$ ($\cdTypeRep$ a) -> m b) -> a -> m b
  $\cdFromPureTwo$ :: ($\cdClassMemorist$ s m, $\cdClassRepr$ a, $\cdClassRepr$ b) => ($\cdThunk$ ($\cdTypeRep$ a) -> $\cdThunk$ ($\cdTypeRep$ b) -> m c) -> a -> b -> m c
\end{lstlisting}
that take a translated function and input in pure types to handle this process.
As a result, we do not need to define generators and shrinkers for these representation types;
we rely on those for the pure types, using \QuickCheck's built-in ones for common types.


For demands on computation results, we define generators and shrinkers for the demand representations
by instantiating \QuickCheck's \cdh{Arbitrary} type class accordingly.
Because values of demand types share structures similar to those of the original types,
we can define their generators and shrinkers similarly.
Thus, the main concern here is the demand \cdhmtx{\cdThunkDem} for thunks.
Since it is an option on a thunk, we define its generator and shrinker
to resemble those of the \cdhx{Maybe} type, that is,
\begin{lstlisting}[style=Haskell,mathescape]
  instance Arbitrary1 $\cdThunkDem$ where
    liftArbitrary arb = frequency [(1, return $\cdSkip$), (3, liftM $\cdNeed$ arb)]

    liftShrink shr ($\cdNeed$ x) = $\cdSkip$ : [ $\cdNeed$ x' | x' <- shr x ]
    liftShrink _   $\cdSkip$     = []

  instance Arbitrary a => Arbitrary ($\cdThunkDem$ a) where
    arbitrary = arbitrary1
    shrink = shrink1
\end{lstlisting}
Specifically, the generator produces \cdhmtx{\cdSkip} approximately one quarter of the time
and \cdhm{$\cdNeed$ x} the rest of the time, with the inner \cd{x} produced using
the generator defined for the \cdh{Arbitrary} instance for type \cd{a}.
The \cdh{frequency} combinator is used to specify this desired frequency.
For shrinking, the candidates for \cdhm{$\cdNeed$ x} include
\cdhmtx{\cdSkip} and \cdhm{$\cdNeed$ y} for each shrink candidate \cd{y} of \cd{x},
whereas \cdhmtx{\cdSkip} has no smaller value.

In practice, we do not merely want a random demand;
instead, we require the generated demand to match the structure of the computation result.
Without this constraint, the generator for \cdhmtx{\cdListD} may produce \cdhmtx{\cdNilD},
representing a demand for the empty list, even if the actual computation result is a nonempty list.
To handle this issue, we define the following class
\begin{lstlisting}[style=Haskell,mathescape]
  class ($\cdClassDemand$ a, Arbitrary ($\cdTypeDem$ a), Show ($\cdTypeDem$ a)) => $\cdDemandArb$ a where
    $\cdArbDemFrom$ :: a -> Gen ($\cdTypeDem$ a)
\end{lstlisting}
in which \cdhmtx{\cdArbDemFrom} describes the random generation of a demand
matching the value resulting from evaluating a Memorist-translated program.
In particular, for thunks \cdhmtx{\cdThunk}, we instantiate \cdhmtx{\cdArbDemFrom} as follows,
so that the generator randomly returns either a needed value (\cdhmx{$\cdNeed$ x})
or an entirely skipped thunk (\cdhmtx{\cdSkip}): \\
\begin{minipage}[t]{.55\textwidth}
\begin{lstlisting}[style=Haskell,mathescape,style=minipage]
  instance $\cdDemandArb$ a => $\cdDemandArb$ ($\cdThunk$ a) where
    $\cdArbDemFrom$ ($\cdThunk$ _ x _) = do
      x' <- $\cdArbDemFrom$ x
      $\cdArbWrap$ x'
\end{lstlisting}
\vspace{2ex}
\end{minipage}
\hfill%
\begin{minipage}[t]{.4\textwidth}
\begin{lstlisting}[style=Haskell,mathescape,style=minipage]
  $\cdArbWrap$ :: a -> Gen ($\cdThunkDem$ a)
  $\cdArbWrap$ x = do
    d <- (arbitrary :: Gen ($\cdThunkDem$ ()))
    return $\$$ case d of
      $\cdNeed$ _ -> $\cdNeed$ x
      $\cdSkip$   -> $\cdSkip$
\end{lstlisting}
\end{minipage} \\[1ex]
Instantiating \cdhmtx{\cdArbDemFrom} for other types essentially mirrors
the construction of the respective data structures and applies \cdhmtx{\cdArbWrap} wherever thunks occur.
We note that the implementation relies on the lazy evaluation of the evaluator itself
to handle some potentially infinite computations.
If \cdhmtx{\cdArbWrap} randomly returns \cdhmtx{\cdSkip}, laziness dictates that
\cdhmtx{\cdArbDemFrom} need not evaluate \cdh{x} inside the thunk at all.
Implementing in a lazy language such as Haskell greatly simplifies this matter;
otherwise, we would need to ensure that the computation is performed lazily.
We then chain everything together through the following classes
\begin{lstlisting}[style=Haskell,mathescape]
  class ($\cdClassRepr$ a, $\cdClassDemand$ ($\cdTypeRep$ a)) => $\cdReprDemand$ a
  class ($\cdReprDemand$ a, $\cdDemandArb$ ($\cdTypeRep$ a)) => $\cdReprDemandArb$ a
\end{lstlisting}
so that every ordinary Haskell type \cdh{a} in this class has a \MemoristRepresentation,
for which there is a demand type with a \QuickCheck generator and shrinker defined.

\subsection{The testing interface} \label{sec:interface--testing-spec}

We define several additional functions to make cost specification and testing more systematic.
Firstly, we are often interested in testing whether a cost bound holds for all inputs to the program
(with or without further constraints) \emph{and} for all demands on
the resulting value that match the structure of the value.
The following combinator, specializing \QuickCheck's \cdh{forAll} combinator,
captures the assertion of a property over all demands on a value:
\begin{lstlisting}[style=Haskell,mathescape]
  $\cdForAllDem$ :: (Testable prop, $\cdDemandArb$ a) =>
    $\cdAnnotated$ a -> ($\cdTypeDem$ a -> $\cdCost$ -> prop) -> Property
  $\cdForAllDem$ x pf = forAll ($\cdArbDemFrom$ ($\cdAnnotatedValue$ x)) pf'
    where pf' d = pf d $\$$ $\cdCalcCost$ x d
\end{lstlisting}
It takes a function \cdh{pf} that constructs a property in terms of a demand and a cost
and asserts that the property holds for all demands that can be made on the annotated result~\cdh{x}.

With this combinator, we can further define the following function, which constructs
a property from an arithmetic comparator, a program translated into the \MemoristMonad,
and a cost function that specifies the desired cost or cost bound
in terms of the computation result and the demand for it:
\begin{lstlisting}[style=Haskell,mathescape]
  $\cdCompSpecAllDemBy$ :: ($\cdDemandArb$ a, Num n, $\cdClassMemorist$ s m) =>
    (n -> n -> Bool) -> m a -> (a -> $\cdTypeDem$ a -> n) -> Property
\end{lstlisting}
It essentially states that the lazy evaluation cost of running the given program
and the cost calculated according to the given cost function satisfy the comparison relation.
By instantiating the comparator with \cdh{<=}, \cdh{>=}, and \cdh{==},
we immediately obtain three specifications stating that the cost of
lazily evaluating the program under any demand is upper-bounded by, lower-bounded by,
or exactly equal to the given bound or concrete cost, respectively:
\begin{lstlisting}[style=Haskell,mathescape]
  $\cdUpperboundby$ :: ($\cdDemandArb$ a, Real n, $\cdClassMemorist$ s m) =>
    m a -> (a -> $\cdTypeDem$ a -> n) -> Property
  $\cdLowerboundby$ :: ($\cdDemandArb$ a, Real n, $\cdClassMemorist$ s m) =>
    m a -> (a -> $\cdTypeDem$ a -> n) -> Property
  $\cdExactly$ :: ($\cdDemandArb$ a, Integral n, $\cdClassMemorist$ s m) =>
    m a -> (a -> $\cdTypeDem$ a -> n) -> Property
\end{lstlisting}
In our actual implementation, we have defined a few more such combinators
for specifying cost bounds conveniently.

To illustrate how these combinators work, we consider the standard list appending function
\begin{lstlisting}[style=Haskell]
  (++) []     ys = ys
  (++) (x:xs) ys = x : xs ++ ys
\end{lstlisting}
whose translation into the \MemoristMonad, named \cdhmtx{\cdAppendM}, is as follows.
\begin{lstlisting}[style=Haskell,mathescape]
  $\cdAppendM$ :: $\cdThunk$ ($\cdListT$ a) -> $\cdThunk$ ($\cdListT$ a) -> $\cdMemoristAltM$ ($\cdListT$ a)
  $\cdAppendM$ txs tys = do
    $\cdTick$
    xs <- $\cdForce$ txs
    case xs of
      $\cdNilT$ -> $\cdForce$ tys
      $\cdConsT$ tx txs' -> do
        tzs <- $\cdLazy$ $\$$ $\cdAppendM$ txs' tys
        return $\$$ $\cdConsT$ tx tzs
\end{lstlisting}
In the context of lazy evaluation, the cost of list appending should be bounded
by how much is demanded from the resulting list.
In particular, if subsequent computations demand fewer elements than are present
in the first input list, the computation needs to process only as far as that demand,
without fully traversing the first input list.

As presented above, we can represent demand on lists using the \cdhmtx{\cdListD} type.
Since list appending does not need to know the values of the list elements,
measuring how much is demanded in this case is analogous to measuring the length of the demanded prefix,
which we describe using the \cdhmtx{\cdSizeD} function below:
\begin{lstlisting}[style=Haskell,mathescape]
  $\cdSizeD$ n $\cdNilD$               = n
  $\cdSizeD$ n ($\cdConsD$ _ ($\cdNeed$ d)) = 1 + $\cdSizeD$ n d
  $\cdSizeD$ _ ($\cdConsD$ _ $\cdSkip$)     = 1
\end{lstlisting}
Now we can specify the expected cost bound as a property:
\begin{lstlisting}[style=Haskell,mathescape]
  prop_appendBound xs ys = $\cdFromPureTwo$ $\cdAppendM$ xs ys `$\cdUpperboundby$` \_ d -> $\cdSizeD$ 1 d
\end{lstlisting}
Recall that the \cdhmtx{\cdUpperboundby} combinator takes, in addition to the program in the monad,
a cost description function parametrized by the resulting value of the program and the demand.
The \cd{d} above represents the demand for which our cost bound is specified.
When running tests on this property, \QuickCheck generates both the input
and a demand randomly, based on the resulting value.
Our framework calculates the lazy evaluation cost and compares it with the specified bound.
Checking this property, we observe that it passes all random tests as desired:
\begin{lstlisting}[mathescape]
  quickCheck (prop_appendBound :: [Int] -> [Int] -> Property)
\end{lstlisting}

The cost of the append function is also bounded by the length of its first input list.
We can also specify this bound
\begin{lstlisting}[mathescape]
  quickCheck $\$$ \(xs :: [Int]) (ys :: [Int]) ->
    $\cdFromPureTwo$ $\cdAppendM$ xs ys `$\cdUpperboundby$` \_ _ -> length xs + 1
\end{lstlisting}
and test it.
The same caution discussed earlier applies here:
computing \cd{length xs} works only if \cd{xs} is of finite length.

\section{Case Studies}\label{sec:casestudies}

We present several case studies performed using our framework.

\subsection{Sorting}\label{sec:casestudies--sorting}

We consider some sorting algorithms on lists, starting with insertion sort.
The source definition and its translation into the \MemoristMonad are shown
in~\cref{fig:casestudies-insertionsort-defn}.
We insert \cdhmtx{\cdTick}{}s only before comparisons in \cdhmtx{\cdInsertM}.
This variant of the cost model, \ie~counting the number of comparisons performed,
conforms to the usual practice of analysing comparison-based sorting algorithms
and thus simplifies the cost specification.

\begin{figure}
\begin{minipage}[t]{.45\textwidth}
\begin{lstlisting}[style=Haskell,style=minipage]
insertionSort :: Ord a => [a] -> [a]
insertionSort [] = []
insertionSort (x:xs) =
  insert x (insertionSort xs)
\end{lstlisting}
\end{minipage}
\hfill%
\begin{minipage}[t]{.54\textwidth}
\begin{lstlisting}[style=Haskell,mathescape,style=minipage]
$\cdInsertionSortM$ :: Ord a => $\cdThunk$ ($\cdListT$ a)
                -> $\cdMemoristAltM$ ($\cdListT$ a)
$\cdInsertionSortM$ txs = do
  xs <- $\cdForce$ txs
  case xs of
    $\cdNilT$ -> return $\cdNilT$
    $\cdConsT$ tx txs' -> do
      tys <- $\cdLazy$ $\$$ $\cdInsertionSortM$ txs'
      $\cdInsertM$ tx tys
\end{lstlisting}
\end{minipage} \\
\vspace{\baselineskip}
\begin{minipage}[t]{.45\textwidth}
\begin{lstlisting}[style=Haskell,style=minipage]
insert :: Ord a => a -> [a] -> [a]
insert x []         = [x]
insert x ys@(y:ys') =
  if x <= y
  then x:ys
  else y : insert x ys'
\end{lstlisting}
\end{minipage}
\hfill%
\begin{minipage}[t]{.54\textwidth}
\begin{lstlisting}[style=Haskell,mathescape,style=minipage]
$\cdInsertM$ :: Ord a => $\cdThunk$ a -> $\cdThunk$ ($\cdListT$ a)
        -> $\cdMemoristAltM$ ($\cdListT$ a)
$\cdInsertM$ tx tys = do
  ys <- $\cdForce$ tys
  case ys of
    $\cdNilT$ -> do
      tnil <- $\cdLazy$ $\$$ return $\cdNilT$
      return $\$$ $\cdConsT$ tx tnil
    $\cdConsT$ ty tys' -> do
      x <- $\cdForce$ tx
      y <- $\cdForce$ ty
      $\cdTick$  -- count the number of comparisons
      if x <= y then return $\$$ $\cdConsT$ tx tys
      else do
        tzs <- $\cdLazy$ $\$$ $\cdInsertM$ tx tys'
        return $\$$ $\cdConsT$ ty tzs
\end{lstlisting}
\end{minipage}
  \caption{The insertion sort algorithm (left) and its Memorist translation (right)}
  \Description{Haskell source code of insertion sort and its translation into
    the Memorist monad, with a tick placed before each element comparison.}
  \label{fig:casestudies-insertionsort-defn}
\end{figure}

For comparison-based sorting, the optimal worst-case performance we can expect is
$O(n\log{n})$ for a list with $n$ elements.
This, of course, is not the case for insertion sort:
\begin{lstlisting}[mathescape,escapechar={}]
  > quickCheck $\$$ \(xs :: [Int]) -> $\cdFromPureOne$ $\cdInsertionSortM$ xs `$\cdUpperboundby$`
      \_ _ -> let n = fromIntegral (length xs) in 1 + n * logBase 2 (max 1 n)
  *** Failed! Falsified (after 27 tests and 31 shrinks):  
  [1,1,0,-1,-2,0,-3]
  ConsD (Need (-3)) (Need (ConsD (Need (-2)) (Need ...)))
  Computed cost: 21; Expected: 20.651484454403228
\end{lstlisting}
The demand in the \QuickCheck output above, partly omitted,
demands the entire list except for one element.
One must take into account the fact that an $O(n\log{n})$ complexity does not
necessarily mean that the concrete bound is exactly $n\log{n}$
(or any other choice of logarithm base),
although adjusting the constants can often reveal more information,
which is a simple technique we use in practice.
But for now, let us examine the generated counterexample shown above.
One might complain that the example is too minimal, in response to which we can
ask \QuickCheck to generate and test larger lists or disable shrinking
to obtain examples with larger cost gaps.
Nonetheless, this example reveals an interesting aspect: the performance is bad
when the list is almost reverse-sorted and almost fully demanded.
Indeed, in such cases, insertion sort has to perform an insertion for nearly every element,
and the inserted elements are often among the largest in the respective section of the list.
This makes the number of comparisons quadratic in the list length in the worst case.
The following bound instead passes all tests successfully:
\begin{lstlisting}[mathescape]
  quickCheck $\$$ \(xs::[Int]) -> $\cdFromPureOne$ $\cdInsertionSortM$ xs `$\cdUpperboundby$`
    \_ d -> sizeD 0 d * length xs
\end{lstlisting}

In contrast to the worst-case performance, the best case for insertion sort is
expected to occur when the input list is already sorted.
We test this claim using the \cdh{SortedList} type provided by \QuickCheck
to generate sorted lists, and find that it indeed passes all tests.
\begin{lstlisting}[mathescape]
  quickCheck $\$$ \(xs :: SortedList Int) ->
    let sorted = getSorted xs in
    $\cdFromPureOne$ $\cdInsertionSortM$ sorted `$\cdUpperboundby$` \_ _ -> length sorted
\end{lstlisting}


A more efficient and commonly used sorting algorithm is merge sort,
which recursively halves the input list and sorts and merges the smaller lists into a sorted whole.
We have tested a bottom-up variant,
whose top-level sorting function is translated into the \MemoristMonad as
\begin{lstlisting}[style=Haskell,mathescape]
  $\cdMergesortM$ :: Ord a => $\cdThunk$ ($\cdListT$ a) -> $\cdMemoristAltM$ ($\cdListT$ a)
  $\cdMergesortM$ txs = $\cdMergeAllM$ =<< $\cdLazy$ ($\cdSplitM$ txs)
\end{lstlisting}
that splits the list into singletons first (\cdhmtx{\cdSplitM}) and then repeatedly
merges the smaller lists pairwise to produce the full list (\cdhmtx{\cdMergeAllM}),
comparing the elements and putting them in order during merging.
The full definitions and their translations can be found in the source code of our implementation.
Again, we insert ticks only immediately before the element comparisons,
which occur during the merging of two sublists.

Counting the number of comparisons made, merge sort should always be in $O(n\log{n})$,
where $n$ is the length of the list.
We test the following cost bound
\begin{lstlisting}[style=Haskell,mathescape]
  prop_mergesortUBound xs = $\cdFromPureOne$ $\cdMergesortM$ xs `$\cdUpperboundby$` \_ _ -> n * logBase 2 (max 1 n)
    where n = fromIntegral (length xs) :: Double
\end{lstlisting}
which passes all tests as expected.
On the other hand, merge sort does not benefit from the input being already sorted.
In particular, the linear bound that holds for insertion sort does not hold for merge sort:
\begin{lstlisting}[mathescape,escapechar={}]
  > quickCheck $\$$ \(xs :: SortedList Int) ->
      let sorted = getSorted xs in $\cdFromPureOne$ $\cdMergesortM$ sorted `$\cdUpperboundby$` \_ _ -> length sorted
  *** Failed! Falsified (after 12 tests and 7 shrinks):
  Sorted {getSorted = [0,0,0,0,0]}
  ConsD (Need 0) (Need (ConsD (Need 0) (Need (ConsD (Need 0) Skip))))
  Computed cost: 7; Expected: 5
\end{lstlisting}

We have demonstrated that, for both algorithms, we can test their cost specifications
using our framework by following a simple process.
Through testing, we can quickly identify incorrect claims and gain insights from generated counterexamples.


\subsection{Higher-order functions}

The monadic language of the framework can express higher-order functions.
Consider the right-fold function \cdh{foldr} in A-normal form and its Memorist translation,
presented side by side below.
The translation proceeds as before, even though we have a function as an argument.
Notice that the argument function itself is also of the translated type. \\
\begin{minipage}[t]{.4\textwidth}
\begin{lstlisting}[style=Haskell,style=minipage]
  foldr :: (a -> b -> b)
        -> b -> [a] -> b
  foldr k z [] = z
  foldr k z (x:xs) =
    let acc = foldr k z xs
    in x `k` acc
\end{lstlisting}
\end{minipage}
\hfill %
\begin{minipage}[t]{.55\textwidth}
\begin{lstlisting}[style=Haskell,mathescape,style=minipage]
$\cdFoldrM$ :: $\cdThunk$ ($\cdThunk$ a -> $\cdThunk$ b -> $\cdMemoristAltM$ b)
        -> $\cdThunk$ b -> $\cdThunk$ ($\cdListT$ a) -> $\cdMemoristAltM$ b
$\cdFoldrM$ tk tz txs = do
  $\cdTick$
  xs <- $\cdForce$ txs
  case xs of
    $\cdNilT$ -> $\cdForce$ tz
    $\cdConsT$ ty tys -> do
      ta <- $\cdLazy$ $\$$ $\cdFoldrM$ tk tz tys
      k <- $\cdForce$ tk
      k ty ta
\end{lstlisting}
\end{minipage} \\

To test a cost specification about \cdh{foldr}, an argument function must be supplied.
While the \QuickCheck library provides tools for function generation,
these cannot be used directly because we require translated functions.
Nevertheless, we can still investigate cost properties by
instantiating \cdhmtx{\cdFoldrM} with a concrete function.
Consider \cdh{concat}, which concatenates a list of lists.
We show its definition below on the left and its translation on the right: \\
\begin{minipage}[t]{.4\textwidth}
\begin{lstlisting}[style=Haskell,style=minipage]
  concat :: [[a]] -> [a]
  concat = foldr (++) []
\end{lstlisting}
\end{minipage}
\hfill%
\begin{minipage}[t]{.58\textwidth}
\begin{lstlisting}[style=Haskell,mathescape,style=minipage]
  $\cdConcatM$ :: $\cdThunk$ ($\cdListT$ ($\cdListT$ a)) -> MemoristM ($\cdListT$ a)
  $\cdConcatM$ txs = do
    $\cdTick$
    ta <- lazy $\$$ return $\cdAppendM$
    tz <- lazy $\$$ return $\cdNilT$
    $\cdFoldrM$ ta tz txs
\end{lstlisting}
\end{minipage} \\

We can proceed as usual to test cost specifications about \cdhmtx{\cdConcatM},
such as the following, which states that its lazy evaluation cost is
essentially linear in the demanded length of the resulting list and the number of lists in the input,
accounting for the cost incurred by both \cdh{foldr} and list appending:
\begin{lstlisting}[mathescape]
  quickCheck $\$$ \(xss::[[Int]]) -> $\cdFromPureOne$ $\cdConcatM$ xss
    `$\cdUpperboundby$` \_ d -> 2 * ($\cdSizeD$ 1 d + length xss) + 1
\end{lstlisting}

A comparison can be made by implementing \cdh{concat} using the left-fold function \cdh{foldl} instead.
The definition and translation of \cdh{foldl} are given below. \\
\begin{minipage}[t]{.4\textwidth}
\begin{lstlisting}[style=Haskell]
  foldl :: (b -> a -> b)
        -> b -> [a] -> b
  foldl k z [] = z
  foldl k z (x:xs) =
    let z' = z `k` x
    in foldl k z' xs
\end{lstlisting}
\end{minipage}
\hfill %
\begin{minipage}[t]{.55\textwidth}
\begin{lstlisting}[style=Haskell,mathescape]
$\cdFoldlM$ :: $\cdThunk$ ($\cdThunk$ b -> $\cdThunk$ a -> $\cdMemoristAltM$ b)
       -> $\cdThunk$ b -> $\cdThunk$ ($\cdListT$ a) -> $\cdMemoristAltM$ b
$\cdFoldlM$ tk tz txs = do
  $\cdTick$
  xs <- $\cdForce$ txs
  case xs of
    $\cdNilT$ -> $\cdForce$ tz
    $\cdConsT$ ty tys -> do
      tz' <- $\cdLazy$ $\$$ do k <- $\cdForce$ tk
                       k tz ty
      $\cdFoldlM$ tk tz' tys
\end{lstlisting}
\end{minipage} \\

We call the translated left-folding version of \cdh{concat} \cdhmtx{\cdConcatLM},
to distinguish it from the right-folding one.
By running the tests, we observe that the same cost bound fails for this variant:
\begin{lstlisting}[mathescape,escapechar={}]
  > quickCheck $\$$ \(xss :: [[Int]]) -> $\cdFromPureOne$ $\cdConcatLM$ xss `$\cdUpperboundby$`
      \_ d -> 2 * ($\cdSizeD$ 1 d + length xss) + 1
  *** Failed! Falsified (after 7 tests and 10 shrinks):
  [[0,0],[],[],[]]
  ConsD (Need 0) (Need (ConsD (Need 0) (Need NilD)))
  Computed cost: 16; Expected: 15
\end{lstlisting}
%
If we repeat the tests with larger lists or disable shrinking,
we can obtain counterexamples with larger gaps between the computed and expected costs.
It becomes more obvious that this is not merely a constant error,
suggesting that the mistake likely exists in the implementation of the tested function itself.
In this case, it is because using \cdh{foldl} to define \cdh{concat} incurs
a cost quadratic in the number of elements in the input list.
Notably, in a call-by-need language such as Haskell,
\cdh{foldl} must traverse the entire list and
build up all the unevaluated thunks before producing the first result.
Although testing does not reveal the root cause,
if a programmer mistakenly uses \cdh{foldl} to define a function such as \cdh{concat}
but expects it to be as efficient as a definition using \cdh{foldr},
a simple test run can quickly help catch the bug.

As another example, consider the standard \cdh{map} function,
which takes a function and applies it to each element of a list,
and its translation \cdhmtx{\cdMapMM} into the \MemoristMonad{}: \\
\begin{minipage}[t]{.4\textwidth}
\begin{lstlisting}[style=Haskell,style=minipage]
  map :: (a -> b) -> [a] -> [b]
  map _ []     = []
  map f (x:xs) = f x : map f xs
\end{lstlisting}
\end{minipage}
\hfill%
\begin{minipage}[t]{.55\textwidth}
\begin{lstlisting}[style=Haskell,mathescape,style=minipage]
  $\cdMapMM$ :: $\cdThunk$ ($\cdThunk$ a -> $\cdMemoristAltM$ b) -> $\cdThunk$ ($\cdListT$ a)
         -> $\cdMemoristAltM$ ($\cdListT$ b)
  $\cdMapMM$ tf txs = do
    $\cdTick$
    xs <- $\cdForce$ txs
    case xs of
      $\cdNilT$ -> return $\cdNilT$
      $\cdConsT$ ty tys -> do
        tz <- $\cdLazy$ $\$$ do f <- $\cdForce$ tf
                        f ty
        tzs <- $\cdLazy$ $\$$ $\cdMapMM$ tf tys
        return $\$$ $\cdConsT$ tz tzs
\end{lstlisting}
\end{minipage} \\

Combining \cdh{map} with \cdh{concat} gives us another function, \cdhmtx{\cdConcatMapUnf},
that takes a function, maps it over a list to obtain a list of lists, and then flattens the list.
We give below its definition and monadic translation \cdhmtx{\cdConcatMapUnfM}.
\begin{lstlisting}[style=Haskell,mathescape]
  $\cdConcatMapUnf$ :: (a -> [b]) -> [a] -> [b]
  $\cdConcatMapUnf$ f xs = concat $\$$ map f xs

  $\cdConcatMapUnfM$ :: $\cdThunk$ ($\cdThunk$ a -> $\cdMemoristAltM$ ($\cdListT$ b)) -> $\cdThunk$ ($\cdListT$ a) -> $\cdMemoristAltM$ ($\cdListT$ b)
  $\cdConcatMapUnfM$ tf txs = $\cdTick$ >> ($\cdConcatM$ =<< $\cdLazy$ ($\cdMapMM$ tf txs))
\end{lstlisting}
However, the standard definition is typically expressed using fusion:
\begin{lstlisting}[style=Haskell]
  concatMap f = foldr ((++) . f) []
\end{lstlisting}
This involves function composition, \cdh{(.)}. We encode it in the \MemoristMonad as:
\begin{lstlisting}[style=Haskell,mathescape]
  $\cdComposeM$ :: $\cdClassMemorist$ s m => ($\cdThunk$ b -> m c) -> ($\cdThunk$ a -> m b) -> m ($\cdThunk$ a -> m c)
  $\cdComposeM$ f g = return $\$$ \tx -> $\cdLazy$ (g tx) >>= f
\end{lstlisting}
We do not tick inside \cdhmtx{\cdComposeM} because function composition is typically inlined during compilation.
We can now attempt to translate \cdh{concatMap}, but an additional issue arises.
The translated list appending function has a type of the form
\begin{lstlisting}[style=Haskell,mathescape]
  $\cdThunk$ ($\cdListT$ a) -> $\cdThunk$ ($\cdListT$ a) -> $\cdMemoristAltM$ ($\cdListT$ a)
\end{lstlisting}
which, when supplied to \cdhmtx{\cdComposeM}, does not typecheck.
To address this, we define two combinators:
\begin{lstlisting}[style=Haskell,mathescape]
  $\cdCurryKM$ :: $\cdClassMemorist$ s m => ($\cdThunk$ a -> $\cdThunk$ b -> m c) -> $\cdThunk$ a -> m ($\cdThunk$ b -> m c)
  $\cdUncurryKM$ :: $\cdClassMemorist$ s m => ($\cdThunk$ a -> m ($\cdThunk$ b -> m c)) -> $\cdThunk$ a -> $\cdThunk$ b -> m c
\end{lstlisting}
With these combinators, \cdh{concatMap} can be translated directly as
\begin{lstlisting}[style=Haskell,mathescape]
  $\cdConcatMapM$ :: $\cdThunk$ ($\cdThunk$ a -> $\cdMemoristAltM$ ($\cdListT$ b)) -> $\cdThunk$ ($\cdListT$ a) -> $\cdMemoristAltM$ ($\cdListT$ b)
  $\cdConcatMapM$ tf txs = do
    $\cdTick$
    g <- return $\$$ $\cdCurryKM$ $\$$ $\cdAppendM$
    tk <- $\cdLazy$ $\$$ return . $\cdUncurryKM$ =<< $\cdComposeM$ g =<< $\cdForce$ tf
    tn <- $\cdLazy$ $\$$ return $\cdNilT$
    $\cdFoldrM$ tk tn txs
\end{lstlisting}

We test and compare the two versions of \cdh{concatMap}.
Since we cannot randomly generate Memorist-translated functions yet,
we provide a concrete function \cdhmtx{\cdSingletonM} that takes an element and
returns it as a singleton list while incurring one tick,
which gives us two functions \\
\begin{minipage}[t]{.46\textwidth}
\begin{lstlisting}[style=Haskell,mathescape,style=minipage]
  $\cdConcatMapSingleM$ txs = do
    tf <- $\cdLazy$ $\$$ return $\cdSingletonM$
    $\cdConcatMapM$ tf txs
\end{lstlisting}
\end{minipage}
\hfill%
\begin{minipage}[t]{.46\textwidth}
\begin{lstlisting}[style=Haskell,mathescape,style=minipage]
  $\cdConcatMapSingleUnfM$ txs = do
    tf <- $\cdLazy$ $\$$ return $\cdSingletonM$
    $\cdConcatMapUnfM$ tf txs
\end{lstlisting}
\end{minipage} \\[1ex]
with the only difference being that \cdhmtx{\cdConcatMapSingleM} uses
the standard definition of \cdh{concatMap}, whereas
\cdhmtx{\cdConcatMapSingleUnfM} uses the unfused version.
The following bound should hold for \cdhmtx{\cdConcatMapSingleM}{}, and it passes all tests:
\begin{lstlisting}[mathescape]
  quickCheck $\$$ \(xs :: [Int]) -> $\cdFromPureOne$ $\cdConcatMapSingleM$ xs `$\cdUpperboundby$` \_ d -> 4 * $\cdSizeD$ 1 d + 1
\end{lstlisting}
but fails for \cdhmtx{\cdConcatMapSingleUnfM}{}.
To test \cdhmtx{\cdConcatMapSingleUnfM}{} and find an interesting example,
we use a customized generator
\begin{lstlisting}[style=Haskell,escapechar={}]
   larger = sized $ \k -> chooseInt (10, k + 10) >>= \m -> vectorOf m arbitrary :: Gen [Int]
\end{lstlisting}
that randomly generates lists of \cdh{Int}s with lengths no less than 10.
Specifically, the definition uses the \QuickCheck built-in \cdh{vectorOf} combinator
to produce a list of arbitrarily generated \cdh{Int}s whose length \cdh{m}
is randomly chosen to be between 10 and \cdhm{10 + k},
where \cdh{k} is the size parameter that \QuickCheck uses internally to control the size of the generated test data.
Although \QuickCheck can find a counterexample quickly even when testing with any lists,
requesting larger lists explicitly allows us to observe a more significant gap between
the costs incurred by the different implementations of \cdh{concatMap}.
\begin{lstlisting}[mathescape,escapechar={}]
  > quickCheck $\$$ forAll larger $\$$ \xs -> $\cdFromPureOne$ $\cdConcatMapSingleUnfM$ xs `$\cdUpperboundby$` \_ d -> 4 * $\cdSizeD$ 1 d + 1
  *** Failed! Falsified (after 1 test):
  [0,0,0,0,0,0,0,0,0,0,0]
  ConsD (Need 0) (Need (ConsD Skip (Need (ConsD Skip Skip))))
  Computed cost: 16; Expected: 13
\end{lstlisting}
In fact, the unfused \cdhmtx{\cdConcatMapSingleUnfM} has a larger bound,
accounting for the extra cost of applying \cdh{concat} separately from mapping.
A specification with this corrected bound passes all tests:
\begin{lstlisting}[mathescape]
  quickCheck $\$$ \(xs :: [Int]) -> $\cdFromPureOne$ $\cdConcatMapSingleUnfM$ xs `$\cdUpperboundby$` \_ d -> 5 * $\cdSizeD$ 1 d + 1
\end{lstlisting}
The framework thus provides a handy way to examine the improvement in time efficiency
due to fusion using simple theoretical cost models without hardware concerns.


\subsection{Queues}

The examples we have described thus far are all based on randomly generated instances of input to functions.
In practice, one may also be interested in testing for randomly generated scenarios,
such as randomly generated sequences of operations.
This is especially useful to consider when studying abstract data types.
Correspondingly, the concern is often the average cost---or rather,
the \emph{amortized} cost---of running a sequence of operations on such data structures.
Below we examine two implementations of queues to illustrate this approach to testing.

Queues are data structures supporting enqueuing and dequeueing in a first-in-first-out (FIFO) order.
We describe queues using the class \cdhmtx{\cdQueue} below
\begin{lstlisting}[style=Haskell,mathescape]
  class Queue t where
    $\cdQEmpty$ :: t a
    $\cdEnqueue$ :: t a -> a -> t a
    $\cdDequeue$ :: t a -> $\cdSMaybe$ ($\cdSPair$ a (t a))
\end{lstlisting}
with the corresponding Memorist representation being
\begin{lstlisting}[style=Haskell,mathescape]
  class $\cdQueueT$ t where
    $\cdQEmptyM$ :: $\cdMemoristAltM$ (t a)
    $\cdEnqueueM$ :: $\cdThunk$ (t a) -> $\cdThunk$ a -> $\cdMemoristAltM$ (t a)
    $\cdDequeueM$ :: $\cdThunk$ (t a) -> $\cdMemoristAltM$ (Maybe (a, t a))
\end{lstlisting}
Given a queue, \cdhmtx{\cdEnqueue} adds an element to the queue, whereas
\cdhmtx{\cdDequeue} removes the oldest element and returns it along with the remaining queue.
We wrap the output of \cdhmtx{\cdDequeue} in \cdh{Maybe} to handle
the erroneous case of dequeuing from the empty queue.
The \cdhmtx{\cdSMaybe} and \cdhmtx{\cdSPair} types in the type signature of
\cdhmtx{\cdDequeue} are wrappers around the ordinary \cdh{Maybe} and pair \cdh{(,)} types,
representing ``strict'' variants in which the data constructors are strict in their arguments.
Their Memorist and demand representations are simply \cdh{Maybe} and \cdh{(,)},
respectively, without explicit handling of thunks.
We use them here solely to simplify the translations,
since it is not particularly relevant to the usual amortized analysis
whether dequeue results inside pairs and \cdh{Maybe} values are thunked.

\subsubsection{Batched queue}

\begin{figure}
\begin{minipage}[t]{.45\textwidth}
\begin{lstlisting}[style=Haskell,mathescape,style=minipage]
data $\cdBatchedQueue$ a = $\cdBatchedQueue$ ($\cdSList$ a) ($\cdSList$ a)
\end{lstlisting}
\end{minipage}
\hfill%
\begin{minipage}[t]{.52\textwidth}
\begin{lstlisting}[style=Haskell,mathescape,style=minipage]
data $\cdBatchedQueueT$ a = $\cdBatchedQueueT$ [a] [a]
\end{lstlisting}
\end{minipage} \\
\begin{minipage}[t]{.45\textwidth}
\begin{lstlisting}[style=Haskell,mathescape,style=minipage]
instance $\cdQueue$ $\cdBatchedQueue$ where
  $\cdQEmpty$ :: $\cdBatchedQueue$ a
  $\cdQEmpty$ = $\cdBatchedQueue$ ($\cdSList$ []) ($\cdSList$ [])
\end{lstlisting}
\end{minipage}
\hfill%
\begin{minipage}[t]{.52\textwidth}
\begin{lstlisting}[style=Haskell,mathescape,style=minipage]
instance $\cdQueueT$ $\cdBatchedQueueT$ where
  $\cdQEmptyM$ :: $\cdMemoristAltM$ ($\cdBatchedQueueT$ a)
  $\cdQEmptyM$ = liftA2 $\cdBatchedQueueT$ (pure []) (pure [])
\end{lstlisting}
\end{minipage} \\
\vspace{\baselineskip}
\begin{minipage}[t]{.45\textwidth}
\begin{lstlisting}[style=Haskell,mathescape,style=minipage]
  $\cdEnqueue$ :: $\cdBatchedQueue$ a -> a -> $\cdBatchedQueue$ a
  $\cdEnqueue$ ($\cdBatchedQueue$ f r) x =
    $\cdQCheck$ $\$$ $\cdBatchedQueue$ f $\$$
      $\cdSList$ (x : from$\cdSList$ r)
\end{lstlisting}
\end{minipage}
\hfill%
\begin{minipage}[t]{.52\textwidth}
\begin{lstlisting}[style=Haskell,mathescape,style=minipage]
  $\cdEnqueueM$ :: $\cdThunk$ ($\cdBatchedQueueT$ a) -> $\cdThunk$ a
            -> $\cdMemoristAltM$ ($\cdBatchedQueueT$ a)
  $\cdEnqueueM$ tq tx = do
    $\cdTick$
    $\cdBatchedQueueT$ f r <- $\cdForce$ tq
    x <- $\cdForce$ tx
    $\cdQCheckM$ $\$$ $\cdBatchedQueueT$ f (x:r)
\end{lstlisting}
\end{minipage} \\
\vspace{\baselineskip}
\begin{minipage}[t]{.45\textwidth}
\begin{lstlisting}[style=Haskell,mathescape,style=minipage]
  $\cdDequeue$ :: $\cdBatchedQueue$ a
           -> $\cdSMaybe$ ($\cdSPair$ a ($\cdBatchedQueue$ a))
  $\cdDequeue$ ($\cdBatchedQueue$ ($\cdSList$ []) _) =
    $\cdSMaybe$ Nothing
  $\cdDequeue$ ($\cdBatchedQueue$ ($\cdSList$ (x:f)) r) =
    $\cdSMaybe$ $\$$ Just $\$$ $\cdSPair$
      (x, $\cdQCheck$ ($\cdBatchedQueue$ ($\cdSList$ f) r))
\end{lstlisting}
\end{minipage}
\hfill%
\begin{minipage}[t]{.52\textwidth}
\begin{lstlisting}[style=Haskell,mathescape,style=minipage]
  $\cdDequeueM$ :: $\cdThunk$ ($\cdBatchedQueueT$ a)
            -> $\cdMemoristAltM$ (Maybe (a, $\cdBatchedQueueT$ a))
  $\cdDequeueM$ tq = do
    $\cdTick$
    $\cdBatchedQueueT$ f r <- $\cdForce$ tq
    case f of
      [] -> return Nothing
      x:f' -> do
        q' <- $\cdQCheckM$ $\$$ $\cdBatchedQueueT$ f' r
        return $\$$ Just (x, q')
\end{lstlisting}
\end{minipage} \\
\vspace{\baselineskip}
\begin{minipage}[t]{.45\textwidth}
\begin{lstlisting}[style=Haskell,mathescape,style=minipage]
$\cdQCheck$ :: $\cdBatchedQueue$ a -> $\cdBatchedQueue$ a
$\cdQCheck$ ($\cdBatchedQueue$ ($\cdSList$ []) ($\cdSList$ r)) =
  $\cdBatchedQueue$ ($\cdSList$ (reverse r)) ($\cdSList$ [])
$\cdQCheck$ q = q
\end{lstlisting}
\end{minipage}
\hfill%
\begin{minipage}[t]{.52\textwidth}
\begin{lstlisting}[style=Haskell,mathescape,style=minipage]
$\cdQCheckM$ :: $\cdBatchedQueueT$ a -> $\cdMemoristAltM$ ($\cdBatchedQueueT$ a)
$\cdQCheckM$ ($\cdBatchedQueueT$ [] r) = do
  r' <- $\cdReverseM$' r
  return ($\cdBatchedQueueT$ r' [])
$\cdQCheckM$ q = return q
\end{lstlisting}
\end{minipage}
  \caption{Implementation of the batched queue (left) and its Memorist translation (right).
    The function \cdhmtx{\cdReverseM} is a Memorist translation of
    the list reversal function \cdh{reverse}.}
  \Description{Two side-by-side Haskell listings. The left shows the batched queue over two strict lists, with enqueue, dequeue, and a check function that reverses the rear list when the front is empty. The right shows the same code translated into the Memorist monad, with a tick at the start of each operation.}
  \label{fig:casestudies-queue-batched-defn}
\end{figure}

A well-known implementation of a queue is the batched queue,
whose implementation and the corresponding Memorist translation is shown
in~\cref{fig:casestudies-queue-batched-defn}.
It represents a queue using two lists.
In particular, the lists are strict, so that every computation is immediately performed when invoked.
We encode this strictness by using the \cdhmtx{\cdSList} type that works
similarly to the \cdhmtx{\cdSMaybe} type.
Elements are added from the rear list and removed from the front.
At each enqueue and dequeue, the function \cdh{check} is invoked to check
whether the front list is empty, and if so, to rotate the rear list to the front.

A single enqueue or dequeue might incur a cost linear in the length of the queue due to queue rotation,
though this happens only occasionally if we consider a sequence of queue operations.
Thus in general, we expect the cost of an operation to be much less
when \emph{amortized} over the sequence of operations;
more specifically, it should be constant.

One way to test this claim is to run a sequence of operations and check
if the actual computational cost at the end is indeed constant
when averaged over the total number of operations.
We model such a sequence as a nonempty list of operations,
where operations are represented by the \cdhmtx{\cdQOp} type:
\begin{lstlisting}[style=Haskell,mathescape]
  data $\cdQOp$ a = $\cdOpEnq$ a | $\cdOpDeq$
  newtype $\cdSeqTrace$ a = $\cdSeqTrace$ (NonEmpty ($\cdQOp$ a))
\end{lstlisting}
The generator and shrinker for \cdhmtx{\cdSeqTrace} can be easily defined by
making use of \QuickCheck's \cdh{NonEmptyList} type that generates ordinary lists guaranteed to be nonempty.
We also define a generator for \cdhmtx{\cdQOp} as follows,
prioritizing the generation of \cdhmtx{\cdOpEnq} so that the generated sequence
is less likely to dequeue from the empty queue.
\begin{lstlisting}[style=Haskell,mathescape]
  instance Arbitrary a => Arbitrary ($\cdQOp$ a) where
    arbitrary = frequency [ (3, $\cdOpEnq$ <$\$$> arbitrary), (1, return $\cdOpDeq$) ]
\end{lstlisting}

We note that a sequence of operations can be viewed as an instance of
the more general notion of execution traces,
which we represent using the following \cdhmtx{\cdTrace} class.
\begin{lstlisting}[style=Haskell,mathescape]
  class $\cdTrace$ t where
    $\cdTraceSize$ :: t a -> Int
    $\cdRunTrace$ :: $\cdQueueT$ t1 => $\cdThunk$ (t1 a) -> t a -> $\cdMemoristAltM$ [t1 a]
\end{lstlisting}
We show two of the methods that will be used below.
The \cdhmtx{\cdTraceSize} measures the size of a trace in terms of the total number of operations in it.
For a sequence, this is exactly its length.
The \cdhmtx{\cdRunTrace} simulates running the trace on a queue
(translated into its \MemoristRepresentation type).
The resulting queues are collected in a list inside the \MemoristMonad.
We use a list so that we can handle traces with multiple branches that model the persistent use of queues.

Now we can specify a property asserting that the total cost of running
the entire trace \cdh{t} of operations is linear in the size of the trace:
\begin{lstlisting}[style=Haskell,mathescape]
  $\cdPropBatchedTraceCost$ t = $\cdRunTraceFromPure$ (empty :: $\cdBatchedQueue$ a) t
    `$\cdUpperboundWith$` $\cdMinDemand$ $\$$ \_ _ -> 4 * $\cdTraceSize$ t
\end{lstlisting}
The \cdhmtx{\cdUpperboundWith} combinator is similar to \cdhmtx{\cdUpperboundby} except for
additionally taking a function describing the shape of the demand.
In this case, the \cdhmtx{\cdMinDemand} specifies that we only consider
the minimal demand on the resulting queue, although with the use of strict lists,
the actual demand does not matter here.
Now, by specializing to \cdhmtx{\cdSeqTrace}, tests can be run
on linear sequences of operations, which pass successfully.

However, sometimes a program may have multiple accesses to the same copy of a queue,
such as in a multithreaded program.
We can simulate such execution traces using trees, with nodes being operations
and branching representing occurrences of persistent use of queues:
\begin{lstlisting}[style=Haskell,mathescape]
  newtype $\cdLSTrace$ a = $\cdLSTrace$ (Tree ($\cdQOp$ a))
\end{lstlisting}
Generators for such trees can be defined in several ways,
though not all of them are good at discovering counterexamples in this context.
The default generator for \cdh{Tree}, for instance, is not very effective in our experience.
Instead, we have adapted one described by \citet{Lorenzen2025Lightweight}, who also
discussed a few more trace tree generators used in testing lazy persistent data structures.
Our generator produces trees that typically have a non-branching path initially
and start branching randomly at some node.
This tends to allow some initial building up of the queue,
after which persistent use of the queue is more likely to produce a problematic scenario.
Meanwhile, we use the default shrinker for \cdh{Tree} directly.
Now we instantiate the property to traces of this shape:
\begin{lstlisting}[style=Haskell,mathescape]
  > quickCheck ($\cdPropBatchedTraceCost$ :: $\cdLSTrace$ Int -> Property)
  *** Failed! Falsified (after 85 tests and 38 shrinks): ...
\end{lstlisting}
The claim is falsified, showing that the amortized constant bound
cannot be maintained for the batched queue under persistent usage.

\subsubsection{Banker's queue}

\begin{figure}
\begin{minipage}[t]{.42\textwidth}
\begin{lstlisting}[style=Haskell,mathescape,style=minipage]
data $\cdBankersQueue$ a =
  $\cdBankersQueue$ Int [a] Int [a]
\end{lstlisting}
\end{minipage}
\hfill%
\begin{minipage}[t]{.55\textwidth}
\begin{lstlisting}[style=Haskell,mathescape,style=minipage]
data $\cdBankersQueueT$ a =
  $\cdBankersQueueT$ Int ($\cdThunk$ ($\cdListT$ a)) Int ($\cdThunk$ ($\cdListT$ a))
\end{lstlisting}
\end{minipage} \\
\vspace{\baselineskip}
\begin{minipage}[t]{.42\textwidth}
\begin{lstlisting}[style=Haskell,mathescape,style=minipage]
instance $\cdQueue$ $\cdBankersQueue$ where
  $\cdQEmpty$ :: $\cdBankersQueue$ a
  $\cdQEmpty$ = $\cdBankersQueue$ 0 [] 0 []
\end{lstlisting}
\end{minipage}
\hfill%
\begin{minipage}[t]{.55\textwidth}
\begin{lstlisting}[style=Haskell,mathescape,style=minipage]
instance $\cdQueueT$ $\cdBankersQueueT$ where
  $\cdQEmptyM$ :: $\cdBankersQueueT$ a
  $\cdQEmptyM$ = do
    t1 <- $\cdLazy$ $\$$ return $\cdNilT$
    t2 <- $\cdLazy$ $\$$ return $\cdNilT$
    return $\$$ $\cdBankersQueueT$ 0 t1 0 t2
\end{lstlisting}
\end{minipage} \\
\vspace{\baselineskip}
\begin{minipage}[t]{.42\textwidth}
\begin{lstlisting}[style=Haskell,mathescape,style=minipage]
  $\cdEnqueue$ :: $\cdBankersQueue$ a -> a -> $\cdBankersQueue$ a
  $\cdEnqueue$ ($\cdBankersQueue$ nf f nr r) x =
    $\cdQCheck$ $\$$ $\cdBankersQueue$ nf f (nr+1) (x:r)
\end{lstlisting}
\end{minipage}
\hfill%
\begin{minipage}[t]{.55\textwidth}
\begin{lstlisting}[style=Haskell,mathescape,style=minipage]
  $\cdEnqueueM$ :: $\cdThunk$ ($\cdBankersQueueT$ a) -> $\cdThunk$ a
            -> $\cdMemoristAltM$ ($\cdBankersQueueT$ a)
  $\cdEnqueueM$ tq tx = do
    $\cdTick$
    $\cdBankersQueueT$ nf tf nr tr <- $\cdForce$ tq
    tr' <- $\cdLazy$ $\$$ return $\$$ $\cdConsT$ tx tr
    $\cdQCheckM$ $\$$ $\cdBankersQueueT$ nf tf (nr+1) tr'
\end{lstlisting}
\end{minipage} \\
\vspace{\baselineskip}
\begin{minipage}[t]{.42\textwidth}
\begin{lstlisting}[style=Haskell,mathescape,style=minipage]
  $\cdDequeue$ :: $\cdBankersQueue$ a
          -> $\cdSMaybe$ ($\cdSPair$ a ($\cdBankersQueue$ a))
  $\cdDequeue$ ($\cdBankersQueue$ nf (x:f) nr r) =
    $\cdSMaybe$ $\$$ Just $\$$ $\cdSPair$ (x,
      $\cdQCheck$ ($\cdBankersQueue$ (nf-1) f nr r))
  $\cdDequeue$ _ = $\cdSMaybe$ Nothing
\end{lstlisting}
\end{minipage}
\hfill%
\begin{minipage}[t]{.55\textwidth}
\begin{lstlisting}[style=Haskell,mathescape,style=minipage]
  $\cdDequeueM$ :: $\cdThunk$ ($\cdBankersQueueT$ a)
            -> $\cdMemoristAltM$ (Maybe (a, $\cdBankersQueueT$ a))
  $\cdDequeueM$ tq = do
    $\cdTick$
    $\cdBankersQueueT$ nf tf nr tr <- $\cdForce$ tq
    f <- $\cdForce$ tf
    case f of
      $\cdConsT$ tx tf' -> do
        q <- $\cdQCheckM$ $\$$ $\cdBankersQueueT$ (nf-1) tf' nr tr
        x <- $\cdForce$ tx
        return $\$$ Just (x,q)
      _ -> return Nothing
\end{lstlisting}
\end{minipage} \\
\vspace{\baselineskip}
\begin{minipage}[t]{.42\textwidth}
\begin{lstlisting}[style=Haskell,mathescape,style=minipage]
$\cdQCheck$ :: $\cdBankersQueue$ a -> $\cdBankersQueue$ a
$\cdQCheck$ q@($\cdBankersQueue$ nf f nr r) =
  if nf < nr
  then $\cdBankersQueue$ (nf+nr) f' 0 []
  else q
  where f' = f ++ reverse r
\end{lstlisting}
\end{minipage}
\hfill%
\begin{minipage}[t]{.55\textwidth}
\begin{lstlisting}[style=Haskell,mathescape,style=minipage]
$\cdQCheckM$ :: $\cdBankersQueueT$ a -> $\cdMemoristAltM$ ($\cdBankersQueueT$ a)
$\cdQCheckM$ q@($\cdBankersQueueT$ nf tf nr tr) =
  if nf < nr then do
    t <- $\cdLazy$ $\$$ $\cdReverseM$ tr
    tf' <- $\cdLazy$ $\$$ $\cdAppendM$ tf t
    tr' <- $\cdLazy$ $\$$ return $\cdNilT$
    return $\$$ $\cdBankersQueueT$ (nf+nr) tf' 0 tr'
  else return q
\end{lstlisting}
\end{minipage}
  \caption{Implementation of the banker's queue (left) and its Memorist translation (right)}
  \Description{Two side-by-side Haskell listings. The left shows the banker's queue over two lazy lists with their lengths recorded, rotating when the front list becomes shorter than the rear. The right shows the same code translated into the Memorist monad, with thunked list reversal and appending.}
  \label{fig:casestudies-queue-bankers-defn}
\end{figure}

Contrary to the batched queue, the banker's queue supports amortized
constant-time enqueue and dequeue under persistent usage.
It also uses two lists in which elements are added to the rear list and
removed from the front with queue rotations performed whenever necessary.
Its Haskell implementation and the Memorist translation are presented
in~\cref{fig:casestudies-queue-bankers-defn}.
An expression \cdhm{$\cdBankersQueue$ nf f nr r} is a banker's queue with
a front list \cdh{f} of length \cdh{nf} and a rear list \cdh{r} of length \cdh{nr}.
Compared to the batched queue, the banker's queue always uses lazy lists.
It maintains an invariant that the front list should never be strictly shorter than the rear.
Thus, in both \cdhmtx{\cdEnqueue} and \cdhmtx{\cdDequeue}, we call \cdhmtx{\cdQCheck}
to determine whether the invariant holds after adding or removing an element and,
if not, to invoke a rotation by appending the rear list in reverse order to the front.

The enqueue and dequeue operations are both expected to have amortized
constant time cost, even under persistent usage.
We can repeat the tests previously performed for the batched queue.
Specifically, the expected property is
\begin{lstlisting}[style=Haskell,mathescape]
  $\cdPropBankersTraceCost$ :: $\cdReprDemandArb$ a => $\cdLSTrace$ a -> Property
  $\cdPropBankersTraceCost$ t = $\cdRunTraceFromPure$ (empty :: $\cdBankersQueue$ a) t
    `$\cdUpperboundWith$` $\cdMinDemand$ $\$$ \_ _ -> 4 * $\cdTraceSize$ t
\end{lstlisting}
We consider only the minimal demand (\cdhmtx{\cdMinDemand}) on the resulting queue,
which is essentially equivalent to demanding nothing further \emph{inside}
the lazy lists after an enqueue or dequeue is done.
This time, the specification passes all tests, showing that it is highly probable that
the queue operations indeed have constant time cost amortized over the entire trace.
We also remark that this shows both that the banker's queue exploits
the power of sharing (in addition to demand-drivenness) \emph{and}
that our framework has correctly captured such sharing.
If either of these were missing, the above property would not hold.
When a queue is persistently used, an omission in the design of the data structure
will actually invoke repeated work (as in the case of the batched queue),
while the failure in modelling such sharing in a testing framework would
erroneously produce duplicated cost.


Next, we perform some tests by applying the physicist's method adapted to
lazy persistent data structures~\citep{Okasaki1999Purely},
showing that more advanced cost analysis techniques with alternative cost measures can be used in our framework.
The key idea is to view thunk creation as accumulating debts to be paid off by the execution of queue operations.
While a credit can only be spent once, the same debt can be safely paid off multiple times,
thus accounting for the repeated usage of the same copy of a data structure and the effects of sharing.
The method works by assigning a nonnegative potential to a data structure that
essentially measures how many debts are accumulated so far.
Accordingly, for the banker's queue, we use the difference
between the lengths of the front and the rear lists:
\begin{lstlisting}[style=Haskell,mathescape]
  $\cdPotential$ ($\cdBankersQueue$ nf _ nr _) = max 0 (nf - nr)
\end{lstlisting}

In the lazy persistent case, an amortized cost of an operation is calculated by
subtracting the change in potential from the `complete cost' of the operation.
The complete cost refers to the cost of performing the operation eagerly,
forcing any list reversal and appending to be performed as well if a rotation is incurred.
That is, it is the sum of both the operation's intrinsic cost and the cost that will be actualized if the thunked list reversal and appending are all forced immediately.
Calculating the complete cost is fairly straightforward for programs embedded in the \MemoristMonad{},
since we can calculate the cost as if the entire resulting queue were fully demanded.
Thus, the claim to test is that the amortized cost of an \cdhmtx{\cdEnqueue} or \cdhmtx{\cdDequeue} is constant,
or equivalently, properties of the following form asserting that
the cost of performing an operation \cdh{op} on a queue \cdh{q} when the resulting queue is fully demanded (\ie~the complete cost)
is bounded by the potential change plus some constant \cdh{k}.
\begin{lstlisting}[style=Haskell,mathescape]
  $\cdPropBankersAmortizedCost$ :: $\cdReprDemandArb$ a => $\cdBankersQueue$ a -> $\cdQOp$ a -> Int -> Property
  $\cdPropBankersAmortizedCost$ q op k =
    $\cdRunOpFromPure$ q op `$\cdUpperboundWith$` $\cdFullDemand$ $\$$ \v _ -> k + delta v
    where delta (Just q') = $\cdPotential$ q' - $\cdPotential$ q
          delta _         = 0
\end{lstlisting}
We instantiate the operation and the constant to construct tests
for the enqueue and dequeue operations, respectively.
\begin{lstlisting}[mathescape]
  quickCheck $\$$ \q x -> $\cdPropBankersAmortizedCost$ q ($\cdOpEnq$ x :: $\cdQOp$ Int) 4
  quickCheck $\$$ \q -> $\cdPropBankersAmortizedCost$ q ($\cdOpDeq$ :: $\cdQOp$ Int) 4
\end{lstlisting}
As expected, both properties pass all tests.

\section{Discussion}\label{sec:discussion}

\paragraph{Advantages.}
There are several advantages to our approach to developing the variant of the Memorist Semantics and implementing the property-based framework based on it.
First, our framework effectively yields executable programs that reify cost.
This makes the computation cost of a program observable,
allowing us to treat cost correctness as functional correctness.
The framework admits simple cost models such as numbers of function invocations or numbers of key operations in an algorithm,
facilitating the testing of intuitive cost specifications without hardware or low-level concerns.
It is both conceptually and practically straightforward to use for property-based testing.
Moreover, since cost calculation is based on extracting information from annotations on values,
once a thunk is forced, its annotation can be shared.
Consequently, querying the annotation of an already computed part does not require repeated computation.

Another key advantage of our approach is in handling functions involving potentially infinite data structures.
Such data structures make lazy functional languages versatile,
but pose a challenge for formal reasoning about lazy evaluation cost.
The \ancestralThunkNaming provides a way to address this challenge
and is a key element of our framework that enables testing the cost of functions such as \cdh{replicate}.
For generating unique names without necessarily imposing eagerness,
one may alternatively propose an \cdh{IO}-monad-based method
such as using \cdh{IORef} for mutable references in the \cdh{IO}-monad.
Although such an approach may be feasible, it would require unsafe features such as \cdh{unsafePerformIO}.
It would also break the correspondence between the implementation and the formal semantics, thereby undermining the whole exercise.

Furthermore, the purity and transparency of our approach provide another important benefit by
making it more readily adaptable to different language implementations and other functional languages.
Although we have implemented our framework in Haskell, our approach is not confined to a single language
but should be generally applicable to any functional language
that supports laziness, even when it is not fully lazy.

\paragraph{Finding good counterexamples.}
In property-based testing, the randomly generated example that falsifies a specification
automatically serves as a counterexample.
Sometimes, a single example might not provide much insight on its own.
This can be true for many properties, though perhaps even more so for cost specifications.
Apart from introducing constraints or customizing generators to produce inputs of varying or increasing sizes,
in practice we may consider repeating the tests in the hope of obtaining different counterexamples.
However, in our experience, we often obtain counterexamples for which
the actual cost differs from the specified cost by only a small constant (such as 1), even after repeated tests.
This is partly due to shrinking, which \QuickCheck performs to produce minimal counterexamples.
Thus, one technique we find effective in many cases is to disable shrinking
using \QuickCheck's \cdh{noShrinking} combinator to potentially obtain
larger counterexamples with larger gaps between the actual and specified cost.
This strategy can be employed in, \eg~the insertion sort example in \cref{sec:casestudies--sorting}
when falsifying the $O(n\log{n})$ bound; though it becomes less likely to
produce the characteristic worst-case input in which the list is sorted in reverse.

\paragraph{Automating the translation.}
An essential step in our framework is translating functions into the monadic language.
The translation is mechanical, and the translated versions typically follow
the structures of the source functions in A-normal form~\citep{FlanaganSDF1993Essence}.
Manual translation, however, can be tedious and time-consuming for complex programs.
To show that this process is automatable, we developed a proof-of-concept implementation%
\footnote{The source code of the tool is publicly available at:%
  \url{https://github.com/lastland/hs-monadic-cost-translator}. }
that automatically translates pure Haskell programs into monadic programs
instrumented with \cdhmtx{\cdTick}, \cdhmtx{\cdForce}, and \cdhmtx{\cdLazy}, \etc.
We used LLM-based coding agents to develop this tool,%
\footnote{We used OpenCode, an open-source coding agent, in combination with
  skills such as Matt Pocock's \texttt{grill-with-docs} and \texttt{tdd} skills.
  We used a combination of different large language models.}
which significantly helped us in dealing
with engineering challenges such as handling the volatile and mostly
undocumented GHC internals. Because Haskell has many features
more complex and advanced than the calculus studied for the Memorist
Semantics~\citep{LiLSR2026Memorist}, we limit our tool to a
selected subset. For example, the tool does not support general higher-order
functions, but it supports a subset of higher-order functions that includes
\cd{map}, \cd{filter}, \cd{zipWith}, and \cd{foldr}, \etc. We document all the
supported and unsupported features in the code repository. We leave the
development of a full-scale automated translator and its integration into the
testing framework to future work.

This proof of concept shows that our work can be applied to test real-world
Haskell programs with appropriate tools. However, all the research work was
conducted without this tool, and so none of the contributions in this paper depend on it.
In particular, none of the presented case studies was based on this tool.
On the contrary, we used these manually constructed case studies as test cases
for coding agents to perform test-driven development.

Related to the translation, the \MemoristRepresentation and the demand representation
must be defined for each data structure,
which should be automatable given that they are structurally the same as the original data structures.
The proof-of-concept translator provides some support for user-defined data types.
The approach used by~\citet{FonerZL2018Keep} that uses generic programming
provides a potential direction towards an additional systematic method for this purpose.

\paragraph{Generating random functions for testing.}
Our framework can express and handle higher-order functions,
yet we currently lack a way to generate random argument functions for testing.
Although the \QuickCheck library provides the \cdh{CoArbitrary} and \cdh{Fun} types for function generation,
we cannot use them directly because functions must be translated into the \MemoristMonad
and ideally should have various cost properties.
It may be possible to adapt known techniques for function generation,
although representing the cost descriptions of these functions would likely require extra effort.

\paragraph{Tying the knot.}
While the monadic language of our framework is versatile enough to encode
a variety of programs, it does not cover all of them.
In particular, we cannot express some tying-the-knot definitions,
such as the canonical definition of \cdh{repeat}:
\begin{lstlisting}[style=Haskell,mathescape]
  repeat x = xs where xs = x : xs
\end{lstlisting}
To capture these definitions, we need to handle computations of monadic fixed points,
which we leave to future investigation.

\section{Related Work}\label{sec:related-work}

\paragraph{Call-by-need semantics and cost semantics.}
The current work is based on the Memorist Semantics~\citep{LiLSR2026Memorist},
a cost semantics for call-by-need based on fine-grained tracking of thunks,
along with their cost and dependencies on other thunks.
The call-by-need evaluation is classically described
by \citeauthor{Launchbury1993Natural}'s Natural Semantics~\citep{Launchbury1993Natural},
which captures demand-drivenness and sharing as thunking and memoization using mutable heaps.
It initially stores unevaluated expressions in heaps, evaluates them when needed,
and modifies the heaps to memoize the results.
There are also reduction semantics that model laziness via the gradual substitution
of a value for a let-bound variable in a term, for one occurrence of a variable
at a time~\citep{AriolaMOFW1995Call,AriolaF1997Call}.
The Clairvoyance Semantics~\cite{HackettH2019Call} is
an alternative big-step semantics modelling call-by-need via nondeterminism.
A variant of it, the Clairvoyance Monad~\citep{LiXW2021Reasoning},
encodes nondeterminism using a monad and represents nondeterministic choices with an option over a thunk type,
and is implemented as a framework for formally verifying lazy evaluation cost in \Coq,
using a logic similar to Incorrectness Logic~\citep{OHearn2020Incorrectness}
to reason about nondeterminism.
The Demand Semantics~\citep{XiaIKCC2024Story}, based on the work of~\citet{BjernerH1989Composition},
takes the Clairvoyance idea further but eliminates the explicit reference to nondeterminism,
by employing bidirectional evaluation for demand and cost inference.
It performs eager, forward evaluation to compute pure output values from pure inputs,
and backward evaluation to infer the minimal input demand and cost from pure inputs and an output demand.
\Citet{ColtharpLIL2026Unifying} proposed a way to unify
the Clairvoyance and Demand Semantics under a functional logic perspective.

\paragraph{Property-based testing of laziness.}
To the best of our knowledge,
although several cost semantics for call-by-need exist in the literature,
there is no existing work applying them to property-based testing,
nor is there much literature on property-based testing of lazy evaluation cost in general.
\Citet{Lorenzen2025Lightweight} implemented a Haskell library based on \QuickCheck
supporting property-based testing of amortized cost of \citeauthor{Okasaki1999Purely}'s
lazy persistent data structures~\citep{Okasaki1999Purely}.
The testing framework uses a \cdh{Thunk} data structure with credits embedded for tracking these credits,
which are bookkeeping mechanisms used in amortized analysis.
A variant of the credit inheritance method underlying the classical amortized analysis is also proposed.
The framework is designed for specifications based on amortized analysis of lazy data structures,
unlike our work that aims to provide a general-purpose framework for testing lazy evaluation cost.
Incidentally, to avoid duplicating the same thunks in the analysis of persistent usage,
unique integers are sometimes assigned to thunks to identify them.
Yet this strategy suffers essentially the same issue as the original Memorist Semantics
if we try to apply it more generally to analyse functions involving potentially
infinite data structures, which our work successfully addresses.
While not directly testing cost specifications,
the StrictCheck framework presented by~\citet{FonerZL2018Keep}, another \QuickCheck-based framework,
facilitates specifying the strictness of Haskell functions and
performing property-based testing of such specifications.
The authors additionally demonstrated the generation of functions of arbitrary strictness
based on the idea of piecemeal consumption of input and production of output.

\paragraph{Formal verification of lazy cost.} 
The Clairvoyance Monad, Demand Semantics and Memorist Semantics previously described
have all been applied to formally verify lazy-evaluation cost in \Coq.
An earlier work by~\citet{Danielsson2008Lightweight}
presents an Agda library for verifying time cost bounds for lazy functional data structures.
\Citet{HandleyVH2020Liquidate} expanded on this approach and developed a monadic framework
in \LiquidHaskell~\citep{Vazou2016Liquid},
a proof assistant based on extending Haskell with refinement types,
for verifying the computation cost of Haskell programs.
Relatedly, \citet{Brugge2024Liquid} employed \LiquidHaskell to prove
the amortized cost of stacks, binomial heaps and a variant of finger trees~\citep{Claessen2020Finger},
though without laziness and sharing.
\Citet{PottierGJM2024Thunks} applied the \irisc framework to verify amortized cost bounds
for several of \citeauthor{Okasaki1999Purely}'s lazy persistent functional data structures in \Coq,
using the Iris separation logic~\citep{SpiesGTJKBD2022Later}
to reason about mutable cells in heaps.

\paragraph{Mechanized and automated analysis of lazy cost.}
On the mechanized inference side, \citet{Sands1990Complexity}
proposed a method based on strictness analysis to mechanically analyse time cost for call-by-need programs.
\Citet{SimoesVFJH2012Automatic} extended the Automatic Amortized Resource Analysis,
a type-based resource analysis framework initially introduced by~\citet{HofmannJ2003Static}
to automatically infer linear cost bounds for call-by-need programs,
by introducing the notion of prepaying cost to account for sharing.
Subsequent extensions of the work handle co-recursion~\citep{VasconcelosJFH2015TypeBased,JostVFH2017Type}
and the derivation of univariate polynomial bounds~\citep{MoreiraVF2020Resource}.

\section{Conclusion and Future Directions}\label{sec:conclusion}
We have presented a framework for property-based testing of computational cost in
lazy functional programs. The key challenge is that, unlike value properties,
cost properties must account for demand and sharing while remaining executable
over potentially infinite structures.
We addressed this challenge by introducing \ancestralThunkNaming,
a compositional naming scheme that replaces a global thunk
allocation order with names derived from the computation tree.
This yields an executable cost semantics that remains faithful
to call-by-need evaluation while supporting testing.
Our formalization in \Coq establishes that the new semantics is sound and preserves
the cost computed by the original Memorist Semantics. Our Haskell implementation
demonstrates that it can be integrated with property-based testing in practice.
The resulting framework enables cost bounds to be stated and tested directly,
uncovering concrete counterexamples when specifications are violated.
An interesting direction for future work is to extend the framework beyond cost bounds
to other resource properties, such as space usage,
and to investigate how cost testing can be further automated to support
the development and maintenance of lazy programs with strong performance guarantees at scale.

\bibliographystyle{ACM-Reference-Format}
\bibliography{references}

@inproceedings{Launchbury1993Natural,
  author       = {John Launchbury},
  editor       = {Mary S. Van Deusen and
                  Bernard Lang},
  title        = {A Natural Semantics for Lazy Evaluation},
  booktitle    = {Conference Record of the Twentieth Annual {ACM} {SIGPLAN-SIGACT} Symposium
                  on Principles of Programming Languages, Charleston, South Carolina,
                  USA, January 1993},
  pages        = {144--154},
  publisher    = {{ACM} Press},
  year         = {1993},
  url          = {https://doi.org/10.1145/158511.158618},
  doi          = {10.1145/158511.158618},
  bibsource    = {dblp computer science bibliography, https://dblp.org}
}

@inproceedings{AriolaMOFW1995Call,
  author = {Ariola, Zena M. and Maraist, John and Odersky, Martin and Felleisen, Matthias and Wadler, Philip},
  title = {A Call-by-Need Lambda Calculus},
  year = {1995},
  doi = {10.1145/199448.199507},
  booktitle    = {Conference Record of POPL'95: 22nd {ACM} {SIGPLAN-SIGACT} Symposium
                  on Principles of Programming Languages, San Francisco, California,
                  USA, January 23-25, 1995},
  editor = {Ron K. Cytron and Peter Lee},
  pages = {233--246},
  location = {San Francisco, California, USA},
  publisher    = {{ACM} Press},
  url          = {https://doi.org/10.1145/199448.199507}
}

@article{AriolaF1997Call,
  author = {Ariola, Zena M. and Felleisen, Matthias},
  title = {The call-by-need lambda calculus},
  year = {1997},
  publisher = {Cambridge University Press},
  address = {USA},
  volume = {7},
  number = {3},
  url = {https://doi.org/10.1017/S0956796897002724},
  doi = {10.1017/S0956796897002724},
  journal = {J. Funct. Program.},
  pages = {265--301}
}

@article{HackettH2019Call,
  author       = {Jennifer Hackett and
                  Graham Hutton},
  title        = {Call-by-need is clairvoyant call-by-value},
  journal      = {Proc. {ACM} Program. Lang.},
  volume       = {3},
  number       = {{ICFP}},
  pages        = {114:1--114:23},
  year         = {2019},
  url          = {https://doi.org/10.1145/3341718},
  doi          = {10.1145/3341718},
  bibsource    = {dblp computer science bibliography, https://dblp.org}
}

@Article{LiXW2021Reasoning,
  author    = {Yao Li and Li{-}yao Xia and Stephanie Weirich},
  journal   = {Proc. {ACM} Program. Lang.},
  title     = {Reasoning about the garden of forking paths},
  year      = {2021},
  number    = {{ICFP}},
  pages     = {1--28},
  volume    = {5},
  bibsource = {dblp computer science bibliography, https://dblp.org},
  doi       = {10.1145/3473585},
  url       = {https://doi.org/10.1145/3473585},
}

@Article{XiaIKCC2024Story,
  author    = {Xia, Li{-}yao and Israel, Laura and Kramarz, Maite and Coltharp, Nicholas and Claessen, Koen and Weirich, Stephanie and Li, Yao},
  journal   = {Proc. {ACM} Program. Lang.},
  title     = {Story of Your Lazy Function's Life: {A} Bidirectional Demand Semantics for Mechanized Cost Analysis of Lazy Programs},
  year      = {2024},
  number    = {{ICFP}},
  pages     = {30--63},
  volume    = {8},
  bibsource = {dblp computer science bibliography, https://dblp.org},
  doi       = {10.1145/3674626},
  url       = {https://doi.org/10.1145/3674626},
}

@InProceedings{ColtharpLIL2026Unifying,
  author    = {Coltharp, Nicholas and Libby, Steven and Israel, Laura and Li, Yao},
  booktitle = {Functional and Logic Programming - 18th International Symposium, {FLOPS} 2026, Tsukuba, Japan, May 26-28, 2026, Proceedings},
  title     = {Unifying Hindsight and Foresight - Lazy Cost Analysis as Functional Logic Programming},
  doi       = {10.1007/978-981-92-0184-6\_5},
  editor    = {Sperber, Michael and Komendantskaya, Ekaterina},
  pages     = {118--138},
  publisher = {Springer},
  series    = {Lecture Notes in Computer Science},
  volume    = {16533},
  year      = {2026},
}

@PhdThesis{Vazou2016Liquid,
  author    = {Vazou, Niki},
  school    = {University of California, San Diego, {USA}},
  title     = {Liquid Haskell: Haskell as a Theorem Prover},
  year      = {2016},
  bibsource = {dblp computer science bibliography, https://dblp.org},
  url       = {http://www.escholarship.org/uc/item/8dm057ws},
}

@InProceedings{BjernerH1989Composition,
  author     = {Bjerner, Bror and Holmstr{\"{o}}m, S.},
  booktitle  = {Proceedings of the fourth international conference on Functional programming languages and computer architecture - FPCA ’89},
  title      = {A composition approach to time analysis of first order lazy functional programs},
  year       = {1989},
  pages      = {157--165},
  publisher  = {ACM Press},
  series     = {FPCA '89},
  collection = {FPCA '89},
  doi        = {10.1145/99370.99382},
}

@Article{HandleyVH2020Liquidate,
  author    = {Handley, Martin A. T. and Vazou, Niki and Hutton, Graham},
  journal   = {Proc. {ACM} Program. Lang.},
  title     = {Liquidate your assets: reasoning about resource usage in liquid Haskell},
  year      = {2020},
  number    = {{POPL}},
  pages     = {24:1--24:27},
  volume    = {4},
  bibsource = {dblp computer science bibliography, https://dblp.org},
  doi       = {10.1145/3371092},
}

@InProceedings{Danielsson2008Lightweight,
  author    = {Danielsson, Nils Anders},
  booktitle = {Proceedings of the 35th {ACM} {SIGPLAN-SIGACT} Symposium on Principles of Programming Languages, {POPL} 2008, San Francisco, California, USA, January 7-12, 2008},
  title     = {Lightweight semiformal time complexity analysis for purely functional data structures},
  year      = {2008},
  editor    = {George C. Necula and Philip Wadler},
  pages     = {133--144},
  publisher = {{ACM}},
  bibsource = {dblp computer science bibliography, https://dblp.org},
  doi       = {10.1145/1328438.1328457},
  url       = {https://doi.org/10.1145/1328438.1328457},
}

@Book{Okasaki1999Purely,
  author    = {Okasaki, Chris},
  publisher = {Cambridge University Press},
  title     = {Purely functional data structures},
  year      = {1999},
  isbn      = {978-0-521-66350-2},
  bibsource = {dblp computer science bibliography, https://dblp.org},
}

@Article{JostVFH2017Type,
  author    = {Jost, Steffen and Vasconcelos, Pedro B. and Florido, M{\'{a}}rio and Hammond, Kevin},
  journal   = {J. Autom. Reason.},
  title     = {Type-Based Cost Analysis for Lazy Functional Languages},
  year      = {2017},
  number    = {1},
  pages     = {87--120},
  volume    = {59},
  bibsource = {dblp computer science bibliography, https://dblp.org},
  doi       = {10.1007/S10817-016-9398-9},
  url       = {https://doi.org/10.1007/s10817-016-9398-9},
}

@InProceedings{HofmannJ2003Static,
  author    = {Hofmann, Martin and Jost, Steffen},
  booktitle = {Conference Record of {POPL} 2003: The 30th {SIGPLAN-SIGACT} Symposium on Principles of Programming Languages, New Orleans, Louisisana, USA, January 15-17, 2003},
  title     = {Static prediction of heap space usage for first-order functional programs},
  year      = {2003},
  editor    = {Alex Aiken and Greg Morrisett},
  pages     = {185--197},
  publisher = {{ACM}},
  bibsource = {dblp computer science bibliography, https://dblp.org},
  doi       = {10.1145/604131.604148},
  url       = {https://doi.org/10.1145/604131.604148},
}

@InProceedings{MoreiraVF2020Resource,
  author    = {Moreira, Sara and Vasconcelos, Pedro B. and Florido, M{\'{a}}rio},
  booktitle = {{IFL} 2020: 32nd Symposium on Implementation and Application of Functional Languages, Virtual Event / Canterbury, UK, September 2-4, 2020},
  title     = {Resource Analysis for Lazy Evaluation with Polynomial Potential},
  year      = {2020},
  editor    = {Olaf Chitil},
  pages     = {104--114},
  publisher = {{ACM}},
  bibsource = {dblp computer science bibliography, https://dblp.org},
  doi       = {10.1145/3462172.3462196},
  url       = {https://doi.org/10.1145/3462172.3462196},
}

@InProceedings{Sands1990Complexity,
  author    = {David Sands},
  booktitle = {ESOP'90, 3rd European Symposium on Programming, Copenhagen, Denmark, May 15-18, 1990, Proceedings},
  title     = {Complexity Analysis for a Lazy Higher-Order Language},
  year      = {1990},
  editor    = {Neil D. Jones},
  pages     = {361--376},
  publisher = {Springer},
  series    = {Lecture Notes in Computer Science},
  volume    = {432},
  bibsource = {dblp computer science bibliography, https://dblp.org},
  doi       = {10.1007/3-540-52592-0\_74},
  url       = {https://doi.org/10.1007/3-540-52592-0\_74},
}

@inproceedings{SimoesVFJH2012Automatic,
  author       = {Sim\~{o}es, Hugo and Vasconcelos, Pedro and Florido, M\'{a}rio and Jost, Steffen and Hammond, Kevin},
  editor       = {Thiemann, Peter and Findler, Robby Bruce},
  title        = {Automatic amortised analysis of dynamic memory allocation for lazy functional programs},
  booktitle    = {{ACM} {SIGPLAN} International Conference on Functional Programming,
                  ICFP'12, Copenhagen, Denmark, September 9-15, 2012},
  pages        = {165--176},
  numpages     = {12},
  publisher    = {{ACM}},
  year         = {2012},
  doi          = {10.1145/2364527.2364575},
}

@inproceedings{VasconcelosJFH2015TypeBased,
  author       = {Vasconcelos, Pedro and Jost, Steffen and Florido, M{\'{a}}rio and Hammond, Kevin},
  editor       = {Vitek, Jan},
  title        = {Type-Based Allocation Analysis for Co-recursion in Lazy Functional Languages},
  booktitle    = {Programming Languages and Systems - 24th European Symposium on Programming,
                  {ESOP} 2015, Held as Part of the European Joint Conferences on Theory
                  and Practice of Software, {ETAPS} 2015, London, UK, April 11-18, 2015.
                  Proceedings},
  series       = {Lecture Notes in Computer Science},
  volume       = {9032},
  pages        = {787--811},
  publisher    = {Springer},
  year         = {2015},
  doi          = {10.1007/978-3-662-46669-8\_32},
}

@article{OHearn2020Incorrectness,
  author       = {Peter W. O'Hearn},
  title        = {Incorrectness logic},
  journal      = {Proc. {ACM} Program. Lang.},
  volume       = {4},
  number       = {{POPL}},
  pages        = {10:1--10:32},
  year         = {2020},
  url          = {https://doi.org/10.1145/3371078},
  doi          = {10.1145/3371078},
  bibsource    = {dblp computer science bibliography, https://dblp.org}
}

@Article{PottierGJM2024Thunks,
  author    = {Pottier, Fran{\c{c}}ois and Gu{\'{e}}neau, Arma{\"{e}}l and Jourdan, Jacques{-}Henri and M{\'{e}}vel, Glen},
  title     = {Thunks and Debits in Separation Logic with Time Credits},
  doi       = {10.1145/3632892},
  number    = {{POPL}},
  pages     = {1482--1508},
  volume    = {8},
  journal   = {Proc. {ACM} Program. Lang.},
  year      = {2024}
}

@article{SpiesGTJKBD2022Later,
  author    = {Simon Spies and
               Lennard G{\"{a}}her and
               Joseph Tassarotti and
               Ralf Jung and
               Robbert Krebbers and
               Lars Birkedal and
               Derek Dreyer},
  title     = {Later credits: resourceful reasoning for the later modality},
  journal   = {Proc. {ACM} Program. Lang.},
  volume    = {6},
  number    = {{ICFP}},
  pages     = {283--311},
  year      = {2022},
  url       = {https://doi.org/10.1145/3547631},
  doi       = {10.1145/3547631},
  bibsource = {dblp computer science bibliography, https://dblp.org}
}

@inproceedings{Brugge2024Liquid,
  author       = {van Br{\"{u}}gge, Jan},
  editor       = {Niki Vazou and
                  J. Garrett Morris},
  title        = {Liquid Amortization: Proving Amortized Complexity with LiquidHaskell
                  (Functional Pearl)},
  booktitle    = {Proceedings of the 17th {ACM} {SIGPLAN} International Haskell Symposium,
                  Haskell 2024, Milan, Italy, September 6-7, 2024},
  pages        = {97--108},
  publisher    = {{ACM}},
  year         = {2024},
  url          = {https://doi.org/10.1145/3677999.3678282},
  doi          = {10.1145/3677999.3678282},
  bibsource    = {dblp computer science bibliography, https://dblp.org}
}

@inproceedings{Claessen2020Finger,
  author    = {Koen Claessen},
  editor    = {Tom Schrijvers},
  title     = {Finger trees explained anew, and slightly simplified (functional pearl)},
  booktitle = {Proceedings of the 13th {ACM} {SIGPLAN} International Symposium on
               Haskell, Haskell@ICFP 2020, Virtual Event, USA, August 7, 2020},
  pages     = {31--38},
  publisher = {{ACM}},
  year      = {2020},
  url       = {https://doi.org/10.1145/3406088.3409026},
  doi       = {10.1145/3406088.3409026},
  bibsource = {dblp computer science bibliography, https://dblp.org}
}

@article{Hughes1989Why,
  author       = {John Hughes},
  title        = {Why Functional Programming Matters},
  journal      = {Comput. J.},
  volume       = {32},
  number       = {2},
  pages        = {98--107},
  year         = {1989},
  url          = {https://doi.org/10.1093/comjnl/32.2.98},
  doi          = {10.1093/COMJNL/32.2.98},
  bibsource    = {dblp computer science bibliography, https://dblp.org}
}

@inproceedings{GibbonsH2011Just,
  author       = {Gibbons, Jeremy and Hinze, Ralf},
  editor       = {Chakravarty, Manuel M. T. and Hu, Zhenjiang and Danvy, Olivier},
  title        = {Just do it: simple monadic equational reasoning},
  booktitle    = {Proceeding of the 16th {ACM} {SIGPLAN} international conference on
                  Functional Programming, {ICFP} 2011, Tokyo, Japan, September 19-21,
                  2011},
  pages        = {2--14},
  numpages = {13},
  publisher    = {{ACM}},
  year         = {2011},
  doi          = {10.1145/2034773.2034777}
}

@inproceedings{LiLSR2026Memorist,
  author       = {Xing Li and
                  Yao Li and
                  Peter Schachte and
                  Christine Rizkallah},
  editor       = {Robbert Krebbers},
  title        = {The Memorist Tale: Every Thunk Every Cost All At Once},
  booktitle    = {Programming Languages and Systems - 35th European Symposium on Programming,
                  {ESOP} 2026, Held as Part of the International Joint Conferences on
                  Theory and Practice of Software, {ETAPS} 2026, Turin, Italy, April
                  11-16, 2026, Proceedings, Part {I}},
  series       = {Lecture Notes in Computer Science},
  volume       = {16501},
  pages        = {463--492},
  publisher    = {Springer},
  year         = {2026},
  url          = {https://doi.org/10.1007/978-3-032-22720-1\_17},
  doi          = {10.1007/978-3-032-22720-1\_17},
  bibsource    = {dblp computer science bibliography, https://dblp.org}
}

@inproceedings{FlanaganSDF1993Essence,
  author       = {Flanagan, Cormac and Sabry, Amr and Duba, Bruce F. and Felleisen, Matthias},
  editor       = {Cartwright, Robert},
  title        = {The Essence of Compiling with Continuations},
  booktitle    = {Proceedings of the {ACM} SIGPLAN'93 Conference on Programming Language
                  Design and Implementation (PLDI), Albuquerque, New Mexico, USA, June
                  23-25, 1993},
  pages        = {237--247},
  publisher    = {{ACM}},
  year         = {1993},
  url          = {https://doi.org/10.1145/155090.155113},
  doi          = {10.1145/155090.155113},
  bibsource    = {dblp computer science bibliography, https://dblp.org}
}

@InProceedings{ClaessenH2000QuickCheck,
  author    = {Claessen, Koen and Hughes, John},
  booktitle = {Proceedings of the Fifth {ACM} {SIGPLAN} International Conference on Functional Programming {(ICFP} '00), Montreal, Canada, September 18-21, 2000},
  title     = {{QuickCheck}: a lightweight tool for random testing of Haskell programs},
  doi       = {10.1145/351240.351266},
  editor    = {Odersky, Martin and Wadler, Philip},
  pages     = {268--279},
  publisher = {{ACM}},
  numpages  = {12},
  year      = {2000},
}

@Article{FonerZL2018Keep,
  author  = {Foner, Kenneth and Zhang, Hengchu and Lampropoulos, Leonidas},
  title   = {Keep your laziness in check},
  doi     = {10.1145/3236797},
  number  = {{ICFP}},
  pages   = {102:1--102:30},
  volume  = {2},
  journal = {Proc. {ACM} Program. Lang.},
  year    = {2018}
}

@inproceedings{Lorenzen2025Lightweight,
  author = {Lorenzen, Anton},
  editor = {Morris, J. Garrett and Xie, Ningning},
  title = {Lightweight Testing of Persistent Amortized Time Complexity in the Credit Monad},
  year = {2025},
  publisher = {{ACM}},
  doi = {10.1145/3759164.3759351},
  booktitle = {Proceedings of the 18th {ACM} {SIGPLAN} International Haskell Symposium, Haskell 2025, Singapore, October 12-18, 2025},
  pages = {80--93},
  numpages = {14},
}

\end{document}